\PassOptionsToPackage{dvipsnames}{xcolor}
\documentclass[a4paper, reqno]{amsart}
\usepackage[T1]{fontenc}
\usepackage[utf8]{inputenc} 
\usepackage{amsmath, amssymb, amsthm}
\usepackage{mathrsfs}
\usepackage{mathtools}
\usepackage{dsfont}
\usepackage{array}
\usepackage{multirow}
\usepackage{booktabs}
\usepackage{subcaption}
\usepackage{pgfplots}
\usepackage{url}
\usepackage{bm}
\usepackage{tikz}
\usepackage{listings}
\usepackage{nicematrix}
\usetikzlibrary{patterns}
\usepgfplotslibrary{fillbetween} 

\usepackage{algorithm}
\usepackage[noEnd=true]{algpseudocodex}
\algnewcommand{\Compute}{\State \textbf{compute} }
\algnewcommand{\Precompute}{\State \textbf{precompute} }
\newcommand\hh[1]{\vphantom{\rule{0pt}{#1}}}
\DeclareFontEncoding{LS1}{}{}
\DeclareFontSubstitution{LS1}{stix}{m}{n}
\DeclareSymbolFont{stixletters}{LS1}{stix}{m}{it}
\DeclareMathAccent{\lvec}{\mathord}{stixletters}{"91}
\DeclareMathAccent{\vec}{\mathord}{stixletters}{"92}
\DeclareMathAccent{\vecev}{\mathord}{stixletters}{"95}

\usepackage[giveninits, maxbibnames=99, backend=biber, eprint=false, doi=true, url=false, isbn=false, sortcites=true]{biblatex}

\AtBeginDocument{%
    \setcounter{biburlnumpenalty}{9000}%
    \setcounter{biburllcpenalty}{9000}%
    \setcounter{biburlucpenalty}{9000}%
}

\usepackage[hyperfootnotes=false]{hyperref}

\usepackage{cleveref}
\let\cref\Cref

\graphicspath{{figures/}}

\pgfplotsset{compat=newest}
\usetikzlibrary{arrows.meta}

\newcommand\tikzgraphsettings{\tikzset{
	every node/.style = {
		circle, fill,
		inner sep=1pt,
		minimum size=1.7mm,
		outer sep=1pt,
		font=\footnotesize,
		text=white,
	},
	every label/.append style={font=\footnotesize, text=black},
	every mark/.append style={
		mark size=2.25pt
	},
	empty/.style = {
		font = \small,
		rectangle,
		inner sep=0pt,
		draw=none,
		fill=none
	},
	>=latex}
}

\definecolor{mplblue}{HTML}{1f77b4}
\definecolor{mplorange}{HTML}{ff7f0e}
\definecolor{mplgreen}{HTML}{2ca02c}
\definecolor{mplred}{HTML}{d62728}
\definecolor{mplpurple}{HTML}{9467bd}
\definecolor{mplbrown}{HTML}{8c564b}
\definecolor{mplpink}{HTML}{e377c2}
\definecolor{mplgray}{HTML}{7f7f7f}
\definecolor{mplyellowgreen}{HTML}{bcbd22}
\definecolor{mplcyan}{HTML}{17becf}

\newtheoremstyle{myplain}{}{}{\itshape}{}{\bfseries}{.}{5pt plus 1pt minus 1pt}{\thmname{#1}\thmnumber{ #2}\thmnote{ \normalfont(#3)}}
\theoremstyle{myplain}
\newtheorem{theorem}{Theorem}
\newtheorem*{theorem*}{Theorem}
\newtheorem{proposition}
    {Proposition}
\newtheorem{lemma}
    {Lemma}
\newtheorem{corollary}
    {Corollary}

\newtheoremstyle{mydefinition}{}{}{\normalfont}{}{\bfseries}{.}{5pt plus 1pt minus 1pt}{\thmname{#1}\thmnumber{ #2}\thmnote{ \normalfont(#3)}}
\theoremstyle{mydefinition}
\newtheorem{definition}{Definition}

\theoremstyle{remark}
\newtheorem{remark}{Remark}

\DeclareMathOperator{\diag}{diag}
\DeclareMathOperator{\matspan}{span}
\DeclareMathOperator{\isim}{isim}

\newcommand{\cV}{\mathcal{V}}
\newcommand{\cE}{\mathcal{E}}
\newcommand{\cP}{\mathcal{P}}

\newcommand{\evec}{\mathbf{e}}

\def\ec#1{\bm c^{(#1)}} 

\newcommand\1{\mathbf1}
\newcommand{\Gdir}{L(\vec G)}
\newcommand{\Wdir}{\vec{W}}

\newcommand\restr[2]{{\left.\kern-\nulldelimiterspace#1\mathchoice{\vphantom{\big|}}{}{}{}\right|_{#2}}}

\title[Edge centrality based on matrix functions of the line graph]{Efficient edge centrality measures based\\ on matrix functions of the line graph}

\author[F. Arrigo]{Francesca Arrigo}
\address{Department of Mathematics and Statistics, University of Strathclyde, Glasgow G1 1XH, United Kingdom.}
\email{francesca.arrigo@strath.ac.uk}

\author[N. Deniskin]{Nikita Deniskin}
\address{Scuola Normale Superiore. Pisa, PI 56126, Italy.}
\email{nikita.deniskin@sns.it}

\author[A. Filippo]{Alessandro Filippo}
\address{Department of Mathematics, University of Rome Tor Vergata. Rome, RM 00133, Italy.}
\email{filippo@mat.uniroma2.it}

\author[F. Zigliotto]{Francesco Zigliotto}
\address{Scuola Normale Superiore. Pisa, PI 56126, Italy.}
\email{francesco.zigliotto@sns.it}

\keywords{Complex networks; centrality; walks; edge centrality}
\subjclass{05C50, 05C20, 15A16, 65F60}

\begin{document}

\begin{abstract}
Centrality measures in networks are predominantly defined for nodes but can readily be adapted to handle subgraphs and, more specifically, edges. In this work we show that walk-based edge centralities, defined in terms of the adjacency matrix $W$ of the line graph associated with a network~$G$, can be obtained via straightforward algebraic manipulations from centralities and communicability indices defined using the adjacency matrix or the signless graph Laplacian of $G$, two matrices of much smaller size than~$W$.
The algebraic identities we prove are then leveraged to develop algorithms for the computation of edge walk-based centrality indices that are significantly cheaper, both in time and memory, than strategies working on $W$. Numerical experiments on synthetic and real-world networks validate our findings.

\end{abstract}

\maketitle

\section{Introduction} \label{s:introduction} 
A classical problem in network science is the identification of relevant or important entities within the graph. Generally, when working with nodes, this is achieved by using centrality measures that assign scores to nodes in order to quantify their importance. The higher the score, the more relevant the node is within the network~\cite{newman2018networks}. 

Admittedly, nodes are not the only entities of interest in graphs, and researchers have turned to understanding how to quantify the importance of subgraphs in networks~\cite{everett1999centrality,giscard2018centrality}. 
Paths of length one, i.e., edges, deserve special attention, and centrality measures for edges are the focus of this work. 
Indeed, the identification of important edges is essential for several tasks, such as  determining the vital connections for global connectivity~\cite{ABCMPkemeny2023,BinMeiPol2026} or identifying optimal locations for establishing new links~\cite{ArrBen2016, ArrBerFil2025, ABCMPkemeny2023}. 
Edge-centric analysis proved valuable across several domains, and especially in the analysis of brain networks~\cite{FasBetSpo2022, SchSeg2018,Sun2024,SZSRS2021}. Other domain applications include, among others, traffic optimisation in road networks~\cite{Ramadan2020, Pung2022,LineGraph2Road},  modelling disease spreading \cite{MorKre1997}, social network analysis~\cite{Krawczyk2011}, optimisation problems in wireless communication~\cite{Ganesan2014}, biochemical reactions~\cite{Nacher2004}, and clustering~\cite{EvaLam2010}.

Edge importance is studied from different perspectives in the literature. 
One approach involves updating and downdating techniques, assessing how a global or local network property changes following the addition or deletion of an edge, and quantifying the importance of an edge accordingly~\cite{ArrBen2016, ArrBerFil2025, ArrBen2016UpDown, ABCMPkemeny2023}. 
Alternatively, working with weighted graphs allows for sensitivity-based measures, where graph perturbations are analysed via the derivatives of the adjacency matrix and centrality is attributed according to the induced change in sensitivity~\cite{Schweitzer2023,BinMeiPol2026,NosRei2025sensitivity}. 
Various edge-specific centralities have been proposed over the years, including edge betweenness~\cite{GirNew2002}, edge closeness~\cite{mathad2025closeness}, $k$-path edge centrality~\cite{DeMeo2012}, and measures based on spanning trees~\cite{TMCRF2013} or optimisation of neighbourhood-based objectives \cite{Yang2024}, just to name a few. Other examples can be found in~\cite{KucWasSki2022,ForLatMar2004,BroLeh2022, Yang2024} and references therein.

A more systematic approach to defining edge centrality relies on the line graph construction, where edges are used as nodes of a new graph and links are established based on two-step traversals in the original network~\cite{Bapat2010}. By mapping the edges of the original graph to the vertices of the line graph, one can apply any standard node centrality to evaluate edge importance. This framework has been used to formalise measures such as Eigenedge~\cite{BroLeh2019, Huang2x2019}, edge PageRank~\cite{CCMR2015,CMPR2018, KucWasSki2022}, and edge Katz centrality~\cite{KucWasSki2022, BerGraSimSto2026}.

Of particular interest in this work are edge centralities based on matrix functions, such as the ones introduced in~\cite{DCCMatRei2020, DCCMatRei2021}. 
These generalise the corresponding node centralities \cite{BenBoi2020,EstHigh2010} by applying matrix functions to the adjacency matrix of the line graph. 
When considering these, two natural questions arise; 
(i) since the line graph is constructed directly from node-level interactions, do these edge centralities provide any novel insight beyond node-level metrics? and (ii) given that real-world networks typically have far more edges than nodes, making direct computations on the line graph infeasible for large networks, how can these indices be computed in practice?


This research addresses both points and contributes both theoretical and computational advances to the topic of edge centralities. 
Indeed, we will obtain exact algebraic identities that circumvent the need to explicitly construct the line graph. 
These identities will provide new theoretical insights, as they allow for an interpretation of edge indices in terms of node-level metrics.  
They will allow us to show that all edge centralities can be derived via simple algebraic manipulation from node metrics involving either the adjacency matrix or the signless Laplacian matrix, highlighting once again the well-known connection between graphs and their associated line graphs~\cite{whitney1992congruent}.
Further, our results will provide a framework for computing edge centralities using only node-level matrices, yielding substantial gains in computational efficiency.

The remainder of this paper is organised as follows. After reviewing some standard definitions and notation in \cref{s:background}, \cref{sec:main_results} presents the main theoretical contributions, in the form of exact algebraic identities relating edge centralities to node-level metrics for both undirected and directed simple networks. \cref{s:computational_aspects} delves into the computational aspects of our approaches and describes algorithms for the implementation of our proposed strategies. Finally, \cref{s:experiments} summarises the results of numerical experiments on both real-world and synthetic networks, before conclusions and future extensions are described in \cref{s:conlcusions}.

\section{Background}\label{s:background}
In this section we recall some standard concepts from graph theory~\cite{Estrada2011,CveRowSim2007,BeiBag2021} and introduce the notation that will be used throughout. 

Unless otherwise stated, in the remainder of this work we will denote by $I$ the identity matrix, by $\evec_i$ its $i$th column, and by $\1$ the vector of all ones. 
Given a square matrix $M$, we will denote by $\sigma(M)$ its spectrum, and by $\rho(M)$ its spectral radius. 

\subsection{Graph concepts}\label{ss:graph_concepts}
In the remainder of this paper, we will use the terms \textit{graph} and \textit{network} interchangeably. 

A \emph{directed graph}, or \emph{digraph}, is defined as a pair of sets $\vec G=(V,\vec E)$, where $V$ is the set of \textit{nodes} or \textit{vertices} and $\vec E\subseteq V \times V$ is the set of \textit{edges}. Edges are, by definition, ordered pairs of nodes $\xi=(u,v)$, and $u$ and $v$ will be referred to as the \emph{source} and \emph{target nodes} of edge $\xi$, respectively.
Whenever $\vec E$ is symmetric, the directionality of edges can be disregarded and, instead of considering the pairs of reciprocal edges $(u,v)$ and $(v,u)$, one may consider the unordered pair $\{u,v\}$. In such cases, the graph is said to be  \emph{undirected} and is denoted by $G=(V,E)$. 

An edge from a node to itself is called a \textit{loop}. In this work, we are concerned with the case of loopless graphs, so that $E$ and $\vec E$ are always assumed to be anti-reflexive. We will further suppose that there are no repeated edges.

In a digraph, the \textit{outdegree} of a node $u\in V$ is defined as the number of edges having $u$ as their source, i.e., the number of edges of the form $(u,v)$ for some $v\in V$; similarly, the \textit{indegree} of $u\in V$ is the number of edges having $u$ as their target, i.e., the number of edges in $\vec G$ of the form  $(v,u)$ for $v\in V$. The \textit{total degree} of a node is the sum of its indegree and of its outdegree. 
If $G$ is undirected, outdegree and indegree always coincide and are referred to as the \textit{degree} of the node.

While degree accounts for immediate connections among nodes, the idea of walk can be used to assess long-range interactions. Here and in the following, we will call a \textit{walk of length $k$} from node $u$ to node $v$ any sequence of nodes \({u=u_0, u_1,\ldots,u_k=v}\) such that there exists an edge connecting $u_i$ to $u_{i+1}$ for all $i = 0,\ldots,k-1$. 
Consequently, a digraph (resp., undirected graph) is said to be \textit{strongly connected} (resp., \textit{connected}) if there exists a walk between any two of its nodes.

\medskip 

We conclude this section by recalling the definition of \emph{line graph} of a given graph; see, e.g., \cite{BeiBag2021} and references therein. 
Line graphs provide an alternative, edge-centric, representation of a network. 
We present two separate constructions, for the undirected and directed cases, respectively. 

\begin{definition}\label{def:line_graph}
Given a simple, undirected graph $G=(V,E)$, the \emph{(undirected) line graph} of $G$ is the undirected graph $L(G) = (\cV,\cE)$ whose set of nodes is $\cV=E$ and whose set of edges $\cE$ is built as follows; given $\xi_i,\xi_j\in \cV$, then $\{\xi_i,\xi_j\}\in\cE$ if and only if $|\xi_i\cap\xi_j|=1$. 
\end{definition}

\begin{definition}\label{def:dir_line_graph}
The \emph{directed line graph} $L(\vec G)=(\cV,\vec{\cE})$ of a simple digraph $\vec G=(V,\vec E)$ is the digraph whose set of nodes is $\cV = \vec E$, and whose set of edges $\vec{\cE}$ is built as follows; given $\xi_i,\xi_j\in \cV$, then $(\xi_i,\xi_j)\in\vec{\cE}$  if and only if the target of $\xi_i$ coincides with the source of $\xi_j$ in $\vec G$.
\end{definition}

\begin{figure}[t]
\def\Amod#1#2{%
    \ifnum\numexpr#1<\numexpr#2+1\relax A\number\numexpr#1\relax\else A\number\numexpr#1-4\fi}
\tikzgraphsettings
\begin{tabular}{r@{}c@{\qquad\qquad}r@{}c}
$G=$&\quad
\begin{tikzpicture}[x=0.8cm,y=0.8cm, baseline={(current bounding box.center)}]
\node (0) at (0,0) {};
\node (1) at (1.2,1.2) {};
\node (2) at (-1.2,1.2) {};
\node (3) at (-1.2,-1.2) {};
\node (4) at (1.2,-1.2) {};
\draw (1) to (0);
\draw (0) to (2);
\draw (3) to (0);
\draw (0) to (4);
\def\aa{0.45}
\def\bb{0.93}
\node[empty, text=black] (A1) at (\bb,\aa)   {\footnotesize$\xi_1$};
\node[empty, text=black] (A2) at (-\aa,\bb)  {\footnotesize\,$\xi_2$};
\node[empty, text=black] (A3) at (-\bb,-\aa) {\footnotesize$\xi_3$\,};
\node[empty, text=black] (A4) at (\aa,-\bb)  {\footnotesize$\xi_4$\!};
\end{tikzpicture}
& $L(G)=$&\begin{tikzpicture}[x=0.8cm,y=0.8cm, baseline={(current bounding box.center)}]
\node[rectangle,draw] (1) at (1,1)   [label={[label distance=-2.4]45:$\xi_1$}]  {};
\node[rectangle,draw] (2) at (-1,1)  [label={[label distance=-2]135:$\xi_2$}] {};
\node[rectangle,draw] (3) at (-1,-1) [label={[label distance=-2.2]225:$\xi_3$}] {};
\node[rectangle,draw] (4) at (1,-1)  [label={[label distance=-1.8]-45:$\xi_4$}] {};
\draw (1)--(2);
\draw (1)--(3);
\draw (1)--(4);
\draw (2)--(3);
\draw (2)--(4);
\draw (3)--(4);
\end{tikzpicture}
\\[18mm]
$\vec G=$&\quad\begin{tikzpicture}[x=0.8cm,y=0.8cm, baseline={(current bounding box.center)}]
\node (0) at (0,0) {};
\node (1) at (1.5,1.5) {};
\node (2) at (-1.5,1.5) {};
\node (3) at (-1.5,-1.5) {};
\node (4) at (1.5,-1.5) {};
\foreach\i in {1,...,4}{
    \path[->, draw=black, bend left=20] (\i) to (0) ;
    \path[->, draw=black, bend left=20] (0) to (\i) ;
}
\def\aa{0.45}
\def\bb{1.2}

\node[empty, text=black] (A1) at (\aa,\bb)   {\footnotesize$\xi_5$};
\node[empty, text=black] (A2) at (-\bb,\aa)  {\footnotesize$\xi_6$};
\node[empty, text=black] (A3) at (-\aa,-\bb) {\footnotesize\,\,$\xi_7$};
\node[empty, text=black] (A4) at (\bb,-\aa)  {\footnotesize$\xi_8$};

\node[empty, text=black] (B1) at (\bb,\aa)   {\footnotesize$\xi_1$};
\node[empty, text=black] (B2) at (-\aa,\bb)  {\footnotesize$\xi_2$};
\node[empty, text=black] (B3) at (-\bb,-\aa) {\footnotesize$\xi_3$};
\node[empty, text=black] (B4) at (\aa,-\bb)  {\footnotesize\,\,\,$\xi_4$};
\end{tikzpicture}&
$L(\vec G)=$&
\begin{tikzpicture}[x=0.6cm,y=0.6cm, baseline={(current bounding box.center)}]
\node[rectangle,draw] (A1) at (1,1) [label={[label distance=-2]180:$\xi_5$\!}] {};
\node[rectangle,draw] (A2) at (1,-1) [label={[label distance=-3]90:$\xi_8$\,}] {};
\node[rectangle,draw] (A3) at (-1,-1) [label={[label distance=-2]0:$\xi_7$}] {};
\node[rectangle,draw] (A4) at (-1,1) [label={[label distance=-2]280:\!\!$\xi_6$\,\,\,\,}] {};

\node[rectangle,draw] (B1) at (2,2) [label={[label distance=-2]45:$\xi_1$}] {};
\node[rectangle,draw] (B2) at (2,-2)  [label={[label distance=-3]-45:$\xi_4$}] {};
\node[rectangle,draw] (B3) at (-2,-2) [label={[label distance=-4]225:$\xi_3$}]  {};
\node[rectangle,draw] (B4) at (-2,2)  [label={[label distance=-2]135:$\xi_2$}] {};
\foreach\i in {1,...,4}{
    \draw[->, bend left=15] (A\i) to (B\i);
    \draw[->, bend left=15] (B\i) to (A\i);

    \draw[->, bend left=28] (B\i) to (\Amod{\i+1}{4}); 
    \draw[->, bend left=-34] (B\i) to (\Amod{\i+2}{4});  
    \draw[->, bend left=-28] (B\i) to (\Amod{\i+3}{4}); 
}
\end{tikzpicture}
\end{tabular}
\caption{Comparison between the line graph construction in the undirected and in the directed case. Top left: the original graph~$G$. Top right: the line graph~$L(G)$ associated to~$G$. Bottom left: the directed graph obtained from~$G$ according to the construction in Remark~\ref{r:undirected_is_double_directed}. Bottom right: the directed line graph of $G$.}
\label{f:linegraph_example}
\end{figure}
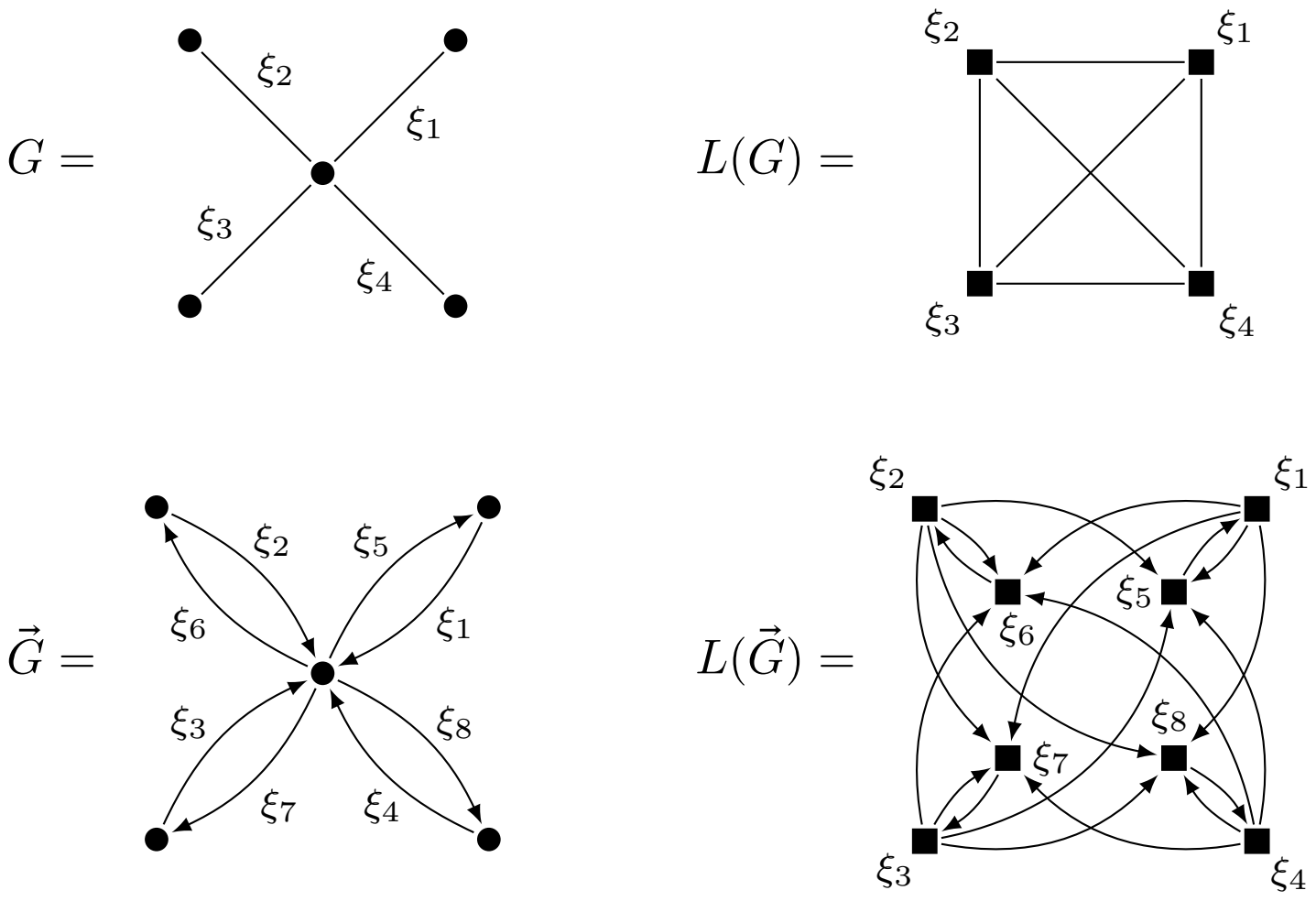

\begin{remark}\label{r:undirected_is_double_directed}
By definition, any undirected graph $G$ with $m$ edges can be viewed as a digraph $\vec G$ with $2m$ edges, where each edge is reciprocated; that is, if $\{u,v\}$ is an edge in $G$, then both $(u,v)$ and $(v,u)$ are edges in $\vec G$. Therefore, we can associate two different line graphs with any undirected graph $G$: the line graph $L(G)$ defined in \cref{def:line_graph} and a directed line graph $L(\vec G)$, as in \cref{def:dir_line_graph}, associated with the directed graph $\vec G$ constructed from $G$ as outlined above. We note that the two line graphs are clearly different, as $L(\vec G)$ will contain twice as many nodes as $L(G)$. The two constructions are exemplified on a small network in \cref{f:linegraph_example}.
\end{remark}

\subsection{Algebraic graph theory}\label{ss:algebraic_graph}
We now review some basic definitions and relations from algebraic graph  theory~\cite{Bapat2010,Zager2008,CveRowSim2007}. To streamline discussion and simplify notation, in this section we will frame our discussion using ``graph'' as a general term, encompassing both undirected and directed networks. Directionality of edges will be specified, using overlying arrows, whenever definitions, notations, or relations differ between the two cases. 
Furthermore, for any graph with $n$ nodes and $m$ edges, we will assume a fixed, arbitrary ordering for both its set of nodes and its set of edges, thus establishing bijections between the set of nodes and~$\{1,2,\ldots,n\}$, and between the set of edges and~$\{1,2,\ldots,m\}$, respectively. This identification will allow us to use both node labels and edge labels as indices in our matrix constructions without ambiguity. 
With this convention, we introduce the adjacency matrix, perhaps the most widely used linear algebraic representation of a graph.

\begin{definition}\label{def:adj_mat}
    The \textit{adjacency matrix} of a graph with $n$ nodes is the binary matrix $M\in\{0,1\}^{n\times n}$ such that $M_{uv}=1$ if and only if node $u$ connects to node $v$ through an edge.
\end{definition}
Henceforth, we  will denote by $A\in\{0,1\}^{n\times n}$ and $W\in\{0,1\}^{m\times m}$ the adjacency matrices of undirected graphs and line graphs, respectively. Overlying arrows will be used to denote adjacency matrices of digraphs ($\vec A$) and of directed line graphs ($\Wdir$).
The edge sets of undirected graphs and line graphs are symmetric by definition, and consequently so are $A$ and $W$; on the other hand, for directed graphs and line graphs, $\vec A\neq (\vec A)^\top$ and $\Wdir\neq (\Wdir)^\top$ in general. 

Adjacency matrices can be used to enumerate walks around the network they represent. 
\begin{lemma} \label{lemma:count_walks}
Given an adjacency matrix $M$, then $[M^k]_{uv}$ is the number of walks of length $k\geq 0$ from node $u$ to node $v$. 
\end{lemma}



The adjacency matrix records in its entries whether two nodes are connected in the underlying graph. Clearly, this is not the only way to encode
this information or, indeed, to represent relations in a network.  
The following definition describes an alternative linear algebraic representation of incidence relations in undirected graphs, recording how nodes and edges are related; see, e.g., \cite{Bapat2010}.
\begin{definition}\label{d:incidence_matrix}
Let $G$ be a simple undirected graph with $n$ nodes and $m$ (undirected) edges. The \textit{$(0,1)$-incidence matrix} of $G$ is the binary matrix $B\in\{0,1\}^{n\times m}$ entrywise defined as 
\[
B_{u\xi} = 
\begin{cases}
    1 & \text{if }\, u\in\xi, \\
    0 & \text{otherwise,}
\end{cases}
\]
for all $u\in V$ and for all $\xi\in E$.
\end{definition}

In the directed case, for the purposes of our work, it is convenient to use two separate matrices, identifying sources and targets of edges, as defined below~\cite{Zager2008}. 
\begin{definition}\label{def:source_target}
Given a digraph $\vec G$ with $n$ nodes and $m$ edges, its \emph{source(-edge) matrix} is the binary matrix~$S\in\{0,1\}^{n\times m}$ entrywise defined as 
\[S_{u\xi} = 
\begin{cases}
    1 & \text{if $u$ is the source node of $\xi$,} \\
    0 & \text{otherwise,}
\end{cases}
\]  
for all $u\in V$ and $\xi\in\vec E$. 
Similarly, the \emph{target(-edge)} or \emph{terminus(-edge) matrix}  is the binary matrix~$T\in\{0,1\}^{n\times m}$ entrywise defined as  
\[T_{v\xi} = 
\begin{cases}
    1 & \text{if $v$ is the target node of $\xi$,} \\
    0 & \text{otherwise,}
\end{cases}
\]  
for all $v\in V$ and $\xi\in\vec E$. 
\end{definition}

Lastly, we recall the definition of the signless Laplacian of undirected simple graphs~\cite{CveRowSim2007}, a matrix which will arise in several of our results in relation to undirected line graphs; see \cref{ss:centrality_undirected} below.

\begin{definition}\label{def:Q}
    Given a simple undirected graph $G$ with $n$ nodes, its \emph{signless (graph) Laplacian} $Q\in\mathbb{R}^{n\times n}$ is defined as 
    \[Q=D+A,\] 
    where $A$ is the adjacency matrix of $G$ and $D\in\mathbb{R}^{n\times n}$ is its \textit{degree matrix}, i.e., the diagonal matrix with diagonal elements $D_{uu}$ equal to the degree of node $u$, for all $u\in V$. 
\end{definition}
The next results summarise known relationships among the matrices just introduced. 

\begin{proposition}[{\cite[Theorem\ 4.4]{BeiBag2021}}] 
\label{p:basic_undir} 
    Let $G$ be a simple undirected graph, and let $L(G)$ be its corresponding (undirected) line graph. In the above notation, the following relations hold
    \[
    Q = B B^\top  \qquad \text{ and } \qquad
    W = B^\top B- 2 I.
    \]
\end{proposition}
\begin{proposition}[{\cite[Proposition\ 2.3]{ArrHigNof2020}}]\label{p:basic_dir} 
    Let $\vec G$ be a simple directed graph with corresponding line graph $\Gdir$. In the above notation, it holds 
    \[
    \vec A = S T^\top  \qquad \text{ and } \qquad
    \Wdir = T^\top S.
    \]
\end{proposition}

\subsection{Walk-based analytical tools for networks}\label{ss:walk-based_centralities}
In this work, we are concerned with centrality measures defined via matrix functions of an adjacency matrix \cite{BenBoi2020,EstHigh2010}. Our first goal is to establish identities between functions of matrices associated with graphs and those of matrices associated with the corresponding line graphs. We begin by recalling standard definitions of centrality, focusing our attention on the following class $\cP$ of functions, originally introduced in~\cite{BenKly2015}, which includes the ones commonly used to define centrality measures in networks:
\begin{equation}\label{eq:P}
    \cP = \Bigl\{ f(x) = \sum_{k=0}^{\infty} c_k x^k,\, |x|<R_f, \,c_{k}> 0 \text{ for all } k\geq 0 \Bigr\},
\end{equation}
\looseness-1
where  $R_f$ is the (finite or infinite) radius of convergence of the series.
Assuming\footnote{Slightly weaker conditions can be found in~\cite[Theorem 4.7]{Higham2008}}, as we will do for the remainder of this section, that $\rho(M) < R_f$,  given any function $f\in\cP$, it is possible to write the matrix function $f(M)$ as the convergent power series 
\begin{equation}\label{eq:power_series}
f(M) = \sum_{k=0}^{\infty} c_k M^k, 
\end{equation}
where here and in the following $M\in\{A,\vec A, W, \Wdir\}$. This expression allows us to define meaningful and easily computable
centrality scores for nodes (when $M= A, \vec A$) or edges (when $M=W, \Wdir$)
as bilinear forms $\evec_u^\top f(M)\evec_u$ or matrix-vector products $f(M)\1$, as well as measures of node communicability $\evec_u^\top f(M)\evec_v$, as we shall see below. Their meaningfulness stems from \cref{lemma:count_walks}, relating the right-hand side of~\eqref{eq:power_series} to walks around the network, while their computability is guaranteed thanks to well-developed  linear algebra software libraries; see, e.g.,~\cite{Higham2008} and references therein. 

The definitions of centrality that can be introduced vary depending on whether the graph under consideration is undirected or directed. 
Generally, we will refer to them as \textit{walk-based centrality measures}. More specifically, for an undirected (line) graph with adjacency matrix $M = M^\top$, two types of walk-based centralities can be introduced for any element $u$ (in $V$ or in $\mathcal{V}$):
\begin{itemize}
    \item $f$-subgraph centrality of $u$: \[\bigl[f(M)\bigr]_{uu}=\sum_{k=0}^\infty c_k[M^k]_{uu},\] 
    \item $f$-total (node) communicability of $u$: \[\bigl[f(M)\1\bigr]_u = \sum_{k=0}^\infty c_k \sum_{v} [M^k]_{uv}.\]
\end{itemize}
Subgraph centrality~\cite{EstRod2005} is commonly computed using the entire function $f(x) = e^x$ and it measures returnability of information by considering a weighted sum of all closed walks centred at $u$. Total communicability is often computed using $f(x) = (1-\alpha x)^{-1}$, for $0<\alpha\rho(M)<1$, in which case it is known as
\textit{Katz centrality} or \textit{$\alpha$-centrality} \cite{Katz1953,Bonacich1987}, or using $f(x) = e^x$ as in \cite{BenKly2013}. It measures the overall information reaching $u$. 

For directed graphs, the directionality of links forces each element to play two roles, depending on whether connections and walks originate or end at a given element. This distinction, which we already encountered when discussing the concepts of outdegree and indegree of a node, is reflected in the definition of total communicability-like measures. Indeed, given an element $u$ in $V$ or $\mathcal{V}$, we can define its centralities as:
\begin{itemize}
    \item $f$-broadcast centrality of $u$: \[\bigl[f(M)\1\bigr]_u=\sum_{k=0}^\infty c_k \sum_{v} [M^k]_{uv};\] 
    \item $f$-receive centrality of $u$: \[\bigl[f(M^\top)\1\bigr]_u=\sum_{k=0}^\infty c_k \sum_{v} [M^k]_{vu}.\]
\end{itemize}
Broadcast centralities measure how well information originates and spreads around the graph from a given element $u$, while receive centrality measures how well information arrives at a given element $u$ after traversing the graph.
A measure of $f$-subgraph centrality can also be defined for directed graphs, with an analogous definition to the one provided above for the undirected case. 
Alternative concepts of subgraph centralities were introduced in~\cite{BenEstKLy2013}, where the authors exploited a bipartite graph construction that allowed distinction between broadcaster and receiver roles for nodes. We refer the interested reader to \cite{BenEstKLy2013} for more details.

Another concept central to our discussion is that of \textit{communicability} between two nodes. For any adjacency matrix  $M$, and for any two entities $u,v$, we define
\begin{itemize}
    \item $f$-communicability from $u$ to $v$:
    \[
        \bigl[f(M)\bigr]_{uv} = \sum_{k=0}^\infty c_k [M^k]_{uv},   
    \]
\end{itemize}
which is a measure of how well information reaches $v$ from $u$ after traversing the network. Clearly, if $M=M^\top$ then $[f(M)]_{uv} = [f(M)]_{vu}$, while if $M\neq M^\top$ the equality does not hold in general.


\medskip
The above centrality and communicability indices have been introduced without focusing on a particular type of element; $u$ and $v$ are nodes in a graph and $M$ is the adjacency matrix of such graph. Since line graphs are also graphs, the above can be used to define \textit{edge walk-based centralities} and \textit{communicabilities} by simply selecting $M=W$ or $M=\Wdir$, as long as $\rho(M)<R_f$. These centrality and communicability indices are the focus of our work. 
The questions addressed here are two; (i) in light of the algebraic relations in \cref{p:basic_undir,p:basic_dir}, can walk-based centralities for edges be derived from centralities and communicabilities of nodes in the underlying network? and (ii) since line graphs normally are of order $\mathcal O(n\log n)$ for real-world networks, is it possible to compute edge centralities more efficiently? 
In the following \cref{sec:main_results}, we prove that algebraic relations exist between edge walk-based centralities and walk-based centralities and communicability indices defined in terms of $Q$, for undirected graphs, or $\vec A$, for directed graphs. 
These relations will in turn enable us to devise efficient algorithms for the computation of these edge centrality measures; see \cref{s:computational_aspects} below.

\section{Main results}\label{sec:main_results}
In this section, our main goal is to derive explicit formulas expressing centrality measures for edges, represented as nodes in a (directed) line graph, in terms of centralities and communicability indices for nodes in their underlying (directed) graph. 
We will show that walk-based centrality measures for edges, which are defined in terms of $\Wdir$ or $W$, can be reformulated in terms of entries (or sums thereof) of matrix functions of~$\vec A$ or~$Q$. 
Our results are built on the decompositions of the adjacency matrices of graphs and line graphs highlighted in \cref{p:basic_undir,p:basic_dir}. To exploit the dual structure of such decompositions, we rely on a core algebraic identity that expresses a matrix function of a product $XY$ in terms of a function of $YX$. An identity of this type can be found, e.g., in~\cite[Thm.\ 1.35]{Higham2008}, 
\begin{equation}
\label{e:nick}
f(XY+zI) = X(YX)^{-1}\bigl(f(YX+zI)-f(z)I\bigr) Y + f(z)I.
\end{equation}
This is, however, ill suited for our purposes, as it assumes invertibility of $YX$, which is rarely verified in practice.  
To overcome this limitation, we prove an alternative matrix identity, which will rely on the concept of \emph{divided difference}.
\begin{definition}\label{d:divided_difference}
Given a complex function~$f:\Omega\to\mathbb{C}$ defined on an open set $\Omega\subseteq\mathbb{C}$ and differentiable at~$z\in\Omega$, we define the \emph{divided difference of $f$ at $z$} as the function\footnote{Divided differences are usually denoted by $f[x+z,z]$ in the literature (see, e.g.,~\cite[Section 3.2]{Higham2008}); we adopt the notation $\Delta_z f(x)$ to emphasise the role of~$x$ as the function argument and of $z$ as a parameter.} $\Delta_z f:\{w-z:w\in\Omega\}\to\mathbb{C}$ such that
\[
\Delta_z f(x)= 
    \begin{cases}
        \frac{f(x+z) - f(z)}{x} & \text{ if } x \neq 0\\
        f'(z)& \text{ if } x = 0.\\
    \end{cases}
\]
\end{definition}
\begin{theorem}\label{t:main}
Let $X \in \mathbb{R}^{m\times n}$ and $Y \in \mathbb{R}^{n\times m}$, and let $f:\Omega\to\mathbb{C}$ be an analytic function defined on an open set~$\Omega$ containing $\sigma(XY+zI)\cup\{z\}$, for a given $z\in\mathbb{C}$. Then $\Delta_zf$ is well defined on $\sigma(YX)$ and we have 
\begin{equation}
\label{e:main}
f(XY+zI) = X\Delta_zf(YX) Y + f(z)I.    
\end{equation}
\end{theorem}
Clearly, when $YX$ is invertible, by definition of divided difference it holds that  $\Delta_zf(YX) = (YX)^{-1}(f(YX+zI)-f(z)I)$, and thus \eqref{e:main} reduces to \eqref{e:nick}. 

The proof of \cref{t:main} relies on the following two lemmas.
\begin{lemma}[{\cite[Thm.{}~1.3.22]{HorJon2012}}
] \label{l:Flanders}
Let $X \in \mathbb{R}^{m\times n}$ and $Y\in \mathbb{R}^{n\times m}$ be two matrices. The spectra of the matrices $XY$ and $YX$ are identical up to $\vert{}m-n\vert{}$ additional zero eigenvalues associated with the matrix of larger dimension.
\end{lemma}

\begin{lemma}[{\cite[Corollary\ 1.34]{Higham2008}}]\label{l:Higham}
Let $X \in \mathbb{R}^{m\times n}$ and $Y \in \mathbb{R}^{n\times m}$ and let $f:\Omega\to\mathbb{C}$ be an analytic function such that $\sigma(XY)\cup\sigma(YX)\subset\Omega$. Then
\[
Yf(XY)= f(YX)Y.
\]
\end{lemma}

\begin{proof}[Proof of \cref{t:main}]
The function $g(x):=f(x+z)$ is analytic on the open set $\Omega_0=\{w-z:w\in\Omega\}$, which contains $\sigma(XY)\cup\{0\}$. Moreover, we have
\begin{equation}
\label{e:Dzf_D0g}
\begin{split}
\Delta_zf(x)&=\begin{cases}
\dfrac{f(x+z)-f(z)}{x}=\dfrac{g(x)-g(0)}{x} & \text{if $x\ne0$}\\
f'(z)=g'(0) & \text{if $x=0$}
\end{cases}\\
&=\Delta_0g(x),
\end{split}
\end{equation} which is analytic on the same domain $\Omega_0$ as $g$. From the scalar identity $g(x)=x\Delta_0g(x)+g(0)$ we obtain
\[
f(XY+zI)=g(XY)=XY\Delta_0g(XY)+g(0)I.
\]
\cref{l:Flanders} ensures that $\sigma(XY)\cup\sigma(YX)\subset\Omega_0$, and thus we can apply \cref{l:Higham} $Y\Delta_0g(XY)=\Delta_0g(YX)Y$, thus obtaining
\[
f(XY+zI)=X\Delta_0g(YX)Y+g(0)I=X\Delta_zf(YX)Y+f(z)I,
\]
as desired.
\end{proof}

In this work, the concept of divided difference $\Delta_zf$, for $z\in\{0,-2\}$, 
will arise in matrix identities where $f\in\cP$. However, even though $f\in\cP$, generally it is not guaranteed that $\Delta_z{f}\in\cP$. 
Still, what can be observed is that if $f(x)=\sum_{k=0}^\infty c_kx^k\in\cP$ has radius of convergence $R_f$, then the divided difference at $z=0$ satisfies
\begin{equation}
\label{e:casez0taylor}
\Delta_0f(x)=\sum_{k=0}^\infty c_{k+1}x^k,
\end{equation}
hence $\Delta_0f\in\cP$ for any $f\in\cP$ and, moreover, $\Delta_0f$ has the same radius of convergence as $f$.

For other choices of $z$ such that $|z|<R_f$, setting $g(x)=f(x+z)$ we have, for $|x|<R_f-|z|$, that
\[
g(x)=f(x+z)=\sum_{k=0}^\infty c_k\sum_{h=0}^k\binom{k}{h}z^{k-h}x^h=\sum_{h=0}^\infty\left[\,\sum\limits_{k=h}^{\infty} c_{k} \binom{k}{h} z^{k-h}\right]x^h,
\]
where exchanging the sums is justified because the series
\[
 \sum_{k=0}^\infty \sum_{h=0}^k\left|c_k\binom{k}{h}z^{k-h}x^h\right|=\sum_{k=0}^\infty c_k\sum_{h=0}^k\binom{k}{h}|z|^{k-h}|x|^h=f(|x|+|z|)<\infty
\]
converges absolutely. From~\eqref{e:Dzf_D0g} and~\eqref{e:casez0taylor} we obtain
\begin{equation}\label{e:divided_diff_taylor}
\Delta_zf(x)=\Delta_0g(x)=\sum_{h=0}^\infty\left[\,\sum\limits_{k=h+1}^{\infty} c_{k} \binom{k}{h+1} z^{k-h-1}\right]x^h.    
\end{equation}

When $z\in\mathbb{R}_{\geq 0}$, the coefficients 
\begin{equation}\label{e:bh_coeff}
b_h:=\sum\limits_{k=h+1}^{\infty} c_{k} \binom{k}{h+1} z^{k-h-1}
\end{equation}
in \eqref{e:divided_diff_taylor} are real and positive, so that $\Delta_zf\in\cP$. On the other hand, when $z\in\mathbb{R}_{<0}$, the condition $\Delta_z{f}\in \cP$ may not always be verified. Nevertheless, the following can be proved. 
 %

\begin{proposition}\label{p:Deltaz_exp/res_in_cP}
    Let $z<0$. In the notation of \cref{t:main} the following holds.
    \begin{itemize}
        \item Suppose $f(x)=e^x\in\cP$ with radius of convergence $R_f = +\infty$. Then $\Delta_zf\in\cP$ and it has radius of convergence  $R_{\Delta_z f} =+\infty$. 
        \item Suppose $f(x) = (1-\alpha x)^{-1}\in\cP$ with radius of convergence $R_f= \alpha^{-1}>0$. Then $\Delta_zf\in\cP$ and it has radius of convergence $R_{\Delta_z f} =(1-z\alpha)/\alpha>R_f$.
    \end{itemize}
\end{proposition}
\begin{proof}
Suppose $f=\exp$. Then, the direct application of \cref{d:divided_difference} gives 
\[
\Delta_z\exp(x)=e^{z}\Delta_0\exp(x),
\]
which belongs to $\cP$ and has radius of convergence $R_{\Delta_z}f=\infty$. Similarly, when $f(x)=(1-\alpha x)^{-1}$ with $|x|<1/\alpha$, from \cref{d:divided_difference} we obtain
\[
\Delta_zf(x)=\dfrac\alpha{(1-\alpha z)^2}\left(1-\dfrac\alpha{1-\alpha z}x\right)^{-1}
\]
which belongs to $\cP$ and has radius of convergence $(1-z\alpha)/\alpha$.
\end{proof}

This result tells us that, for the most commonly used functions in network science (namely, exponential and resolvent), $\Delta_z f\in\cP$ for suitable choices of $z$. 
We emphasise that having $\Delta_z f\in\cP$ is not essential but, when true, it allows the interpretation of objects involving $\Delta_z{f}$ as positively weighted sums of walks, i.e., as walk-based communicability and centrality indices.

\subsection{The case of directed graphs}
We begin by considering the case of a directed graph $\vec G$ and its corresponding line graph $L(\vec G)$, represented by means of their adjacency matrices $\vec A$ and $\Wdir$, respectively. 
The following is a direct application of \cref{t:main} and \cref{p:basic_dir}.
\begin{proposition}\label{t:main_matrix_directed}
Let $\vec{G}$ be a simple digraph with $n$ nodes and $m$ edges, and let $\vec{A}$, $S$ and~$T$ denote its adjacency, source, and target matrices, respectively. Let~$L(\vec G)$ be the directed line graph of $\vec G$ and let $\Wdir$ be its adjacency matrix. 
Finally, consider a function $f\in\cP$ with radius of convergence $R_f$ and assume that \[\sigma({\Wdir})\subset\Omega_{R_f} = \{z\in \mathbb{C}: \, |z|<R_f\}.\]
Then, 
\begin{subequations}
\begin{equation}\label{e:direct_directed}
f(\vec{W}) = f(0) I +T^\top \Delta_{0} f(\vec{A}) \, S
\end{equation}
and
\begin{equation}\label{e:inverse_directed}
f(\vec{A}) = f(0) I + S \,\Delta_{0} f(\vec{W})\, T^\top.
\end{equation}
\end{subequations}
\end{proposition}



Thanks to \cref{t:main_matrix_directed}, we are now in a position to obtain closed-form expressions for the edge subgraph centrality and total communicability on a digraph in terms of functions of $\vec A$. 
Before doing so we notice that, since $f\in\cP$ with radius of convergence $R_f$ and  $\sigma(\Wdir)\cup\{0\}\subset \Omega_{R_f}$, then $f(\Wdir)$ is well defined and admits a convergent power series representation.  \cref{l:Flanders}, together with \cref{p:basic_dir} further imply that $f(\vec A)$ is well defined and admits a convergent power series representation with radius of convergence $R_f$. Finally, by \eqref{e:casez0taylor},  $\Delta_0 f\in\cP$ is also well defined and admits a convergent power series representation, with radius of convergence $R_f$. Hence, by \cref{lemma:count_walks}, entries (or sums thereof) of these matrix functions have a straightforward interpretation in terms of centrality and communicability indices, as detailed below. 
\begin{corollary}\label{c:main_centrality_directed}
Under the assumptions of \cref{t:main_matrix_directed}, if $f\in\cP$, then the $f$-subgraph centrality of an edge $\xi=(u,v)$ is given by
\begin{subequations}
\begin{equation}\label{e:directed_subgraph}
[f(\vec{W})]_{\xi\xi} = f(0)+\bigl[\Delta_{0}f(\vec{A})\bigr]_{vu}
\end{equation}
where $\bigl[\Delta_{0}f(\vec{A})\bigr]_{vu}$ is the $\Delta_{0}f$-communicability from node $v$ to node $u$. Similarly, the broadcast and receive centralities of edge $\xi = (u,v)$ are given by
\begin{equation}\label{e:directed_tc}
[f(\vec{W})\1]_{\xi} = [f(\vec{A})\1]_v \qquad \text{and} \qquad [f(\Wdir^\top)\1]_{\xi} = [f(\vec{A}^{\,\top})\1]_{u},
\end{equation}
\end{subequations}
respectively, where $[f(\vec{A})\1]_v$ and $[f(\vec{A}^{\,\top})\1]_{u}$ are the $f$-broadcast centrality of node $v$ and the $f$-receive centrality of node $u$, respectively. 
\end{corollary}

\begin{proof}
The proof of \eqref{e:directed_subgraph} is straightforward from the fact that $ S\bm{e}_{\xi} = \bm{e}_u$ and $T \bm{e}_{\xi} = \bm{e}_v$. As for \eqref{e:directed_tc}, the result for broadcast centrality follows from \eqref{e:direct_directed}, since
\[\Delta_0f(\vec{A})S\1 = \Delta_0f(\vec{A}) {\bm d}_{\mathrm{out}} = \Delta_0f(\vec{A})\vec{A}\1 = (f(\vec{A})-f(0)I)\1,\]
where $\bm d_{\mathrm{out}} = \vec A \1$ is the outdegree vector and the identity $\Delta_0f(\vec{A})\vec{A}=f(\vec A)-f(0)I$ is obtained from the corresponding scalar relation $\Delta_0f(x)x=f(x)-f(0)$.
Therefore,
\[
[f(\Wdir)\1]_{\xi} = f(0) + \bm{e}_{\xi}^\top T^\top \Delta_0f(\vec{A})S\1 = \bm{e}_{v}^\top f(\vec{A}) \1.
\]
A similar reasoning applies for the case of receive centrality. 
\end{proof}

Centrality measures \eqref{e:directed_subgraph} and \eqref{e:directed_tc} capture two very different types of information. Let us first consider \eqref{e:directed_tc}, which highlights that, remarkably, the edge perspective does not differ from the node perspective when computing broadcast and receive centralities. Specifically, the edge $f$-broadcast centrality of~$\xi$ as a node in $L(\vec G)$ is exactly the $f$-broadcast centrality of the target node of~$\xi$, when $\xi$ is regarded as an edge in $\vec G$. Similarly, the $f$-receive centrality of~$\xi$ in $L(\vec G)$ is precisely the $f$-receive centrality of its source node in $\vec G$. This can be observed, for example, in the results of the numerical experiments within \cite[Sec.~6.2]{DCCMatRei2020}. 

On the other hand, \eqref{e:directed_subgraph} provides an edge-centric metric with a straightforward combinatorial interpretation. \cref{p:basic_dir} and \cref{def:source_target} imply that 
\[
[\Wdir^{k+1}]_{\xi\xi} = [\vec{A}^{k}]_{vu}
\]
for any edge $\xi=(u,v)$ and any $k\geq 0$. 
Hence, any closed walk in $L(\vec G)$ of length $k+1$ centred at the directed edge $\xi = (u,v)$ corresponds to a walk of length $k$ from $v$ to $u$ in $\vec G$, and vice versa. Consequently, the importance of edge $\xi$ consists of a measure of communicability between nodes $v$ and $u$ in $\vec G$ which, intuitively, captures the ease with which information can return to the origin $u$ after traversing the edge $\xi=(u,v)$. 

We note in passing that alternative choices for the line graph of digraphs have been explored in the literature to define walk-based centrality measures~\cite{DCCMatRei2020}. These are discussed within the Appendix (\cref{app_ss:other_line_graphs} below), alongside theoretical results about the centralities induced in \cite{DCCMatRei2020}. 

\medskip
We now move on to the discussion for undirected graphs and their corresponding undirected line graphs.

\subsection{The case of undirected graphs}\label{ss:centrality_undirected}
As in the directed case, we aim to exploit the essentially low-rank structure of $f(W)$ to derive alternative expressions for edge subgraph centrality and total communicability in the undirected setting. However, unlike the directed case which relies on the adjacency matrix $A$ of the graph~\eqref{e:direct_directed}, our expressions for $f(W)$ will involve the signless Laplacian $Q$ (cf., \cref{def:Q}), which naturally arises in this context thanks to \cref{p:basic_undir}. We now state the analogue of \cref{t:main_matrix_directed} in the undirected case.

\begin{proposition}\label{t:main_matrix_undirected}
Let $G$ be an undirected graph with $n$ nodes and $m$ edges, and let $A$, $B$ and $Q$ denote its adjacency matrix, incidence matrix, and signless Laplacian, respectively. Let $L(G)$ be the line graph corresponding to $G$, with adjacency matrix~$W$.  
Finally, consider $f\in\cP$ with radius of convergence $R_f$ and assume that\footnote{When $m>n$, the condition $-2\in\Omega_{R_f}$ is automatically satisfied, since by Lemma~\ref{l:Flanders} we have $0\in\sigma(W+2I)$ and therefore $-2\in\sigma(W)$.}
\begin{equation}\label{e:sigmaWinOmega}\sigma(W)\cup\{-2\}\subset\Omega_{R_f} = \{z\in \mathbb{C}: \, |z|<R_f\}.\end{equation}%
Then, 
\begin{subequations}
\begin{equation}
\label{e:direct_undirected}
f(W) = B^\top \Delta_{-2} f(Q) \, B + f(-2) I.
\end{equation}
Similarly, if $\sigma(Q)\subset \Omega_{R_f}$, it holds 
\begin{equation}
\label{e:inverse_undirected}
f(Q) = B \,\Delta_{0} f(W+2I)\, B^\top + f(0) I.
\end{equation}
\end{subequations}
\end{proposition}

The proof of \cref{t:main_matrix_undirected} follows once again from \cref{t:main} and \cref{p:basic_undir}, where \eqref{e:direct_undirected} is obtained with $X=B^\top$, $Y=B$, $z=-2$ and \eqref{e:inverse_undirected} is obtained with $X=B$, $Y=B^\top$ and $z=0$. \cref{t:main} guarantees that $\Delta_{-2}f(Q)$ is well defined as well.

Unlike the directed case, it is now no longer guaranteed that $\Delta_{-2}f\in\cP$, unless further assumptions are made; cf.~\cref{p:Deltaz_exp/res_in_cP}.
Still, the obtained identities for the edge $f$-subgraph centrality and $f$-total communicability, which do not rely explicitly on $W$, will allow us to design efficient algorithms for the computation of these indices; see \cref{s:computational_aspects} below.

\begin{corollary}\label{c:main_centrality_undirected}
Under the assumptions of \cref{t:main_matrix_undirected}, the $f$-subgraph centrality and $f$-total communicability of an edge $\xi=\{u,v\}$, for any $f\in\cP$, are given by
\begin{subequations}
\begin{equation}
\label{e:undirected_subgraph}
[f(W)]_{\xi\xi}
= f(-2)+(\bm{e}_u+\bm{e}_v)^\top\Delta_{-2}f(Q)(\bm{e}_u+\bm{e}_v),
\end{equation}
and
\begin{equation}
\label{e:undirected_tc}
[f(W)\1]_{\xi} 
=\frac{1}{2}(\bm{e}_u+\bm{e}_v)^\top f(Q-2I)\1,
\end{equation}
\end{subequations}
respectively.
\end{corollary}
\begin{proof}
The expression for the $f$-subgraph centrality follows immediately from \eqref{e:direct_undirected} and
\begin{equation}
\label{e:in_components}    
B\bm{e}_\xi=\bm{e}_u+\bm{e}_v.
\end{equation}
As for the total communicability, right-multiplying \eqref{e:direct_undirected} by the vector of all ones yields
\[f(W)\1 = B^\top \Delta_{-2} f(Q) \, B\1 + f(-2) \1.\]
Noting that 
\[B\1 = \bm{d} = \frac{1}{2}\left( A\1 + D\1\right) = \frac{1}{2} Q\1,\]
where $\bm d$ is the degree vector, we obtain
\[f(W)\1 = \frac{1}{2} B^\top \Delta_{-2} f(Q) Q\1  + f(-2) \1.\]
Then, the following scalar relation
\[\Delta_{-2} f(x) x = f(x-2) - f(-2)\]
implies
\[f(W)\1 = \frac{1}{2} B^\top (f(Q-2I) - f(-2)I)\1  + f(-2) \1 =  \frac{1}{2} B^\top f(Q-2I)\1,\]
which, together with~\eqref{e:in_components}, gives the conclusion.
\end{proof}

Interpreting the relations in \cref{c:main_centrality_undirected} is less straightforward than for the directed case, partly due to the presence of the signless Laplacian $Q$, which, to the best of our knowledge, has seen limited use in the context of network centrality.
To support intuition and gain further insight, let us consider a graph~$G_Q$ whose adjacency matrix is $Q$. This graph will  contain a degree-weighted loop at each node or, equivalently, $d_u$ loops at node $u$, for all $u\in V$.  

Now, we can interpret~\eqref{e:undirected_subgraph} in terms of walk-based measures in $G_Q$. Setting $g(x)=\Delta_{-2}f(x)$, let us assume that $g(x)=\Delta_{-2}f(x)\in\cP$ so that it induces a meaningful walk-based centrality measure; cf. \cref{p:Deltaz_exp/res_in_cP}.
Then, the $f$-subgraph centrality of edge $\xi=\{u,v\}$ is
\begin{equation*}
    [f(W)]_{\xi\xi} = [g(Q)]_{uu} + [g(Q)]_{vv} + 2[g(Q)]_{uv} + f(-2), 
\end{equation*}
which involves the $g$-subgraph centralities of $u$ and $v$ in $G_Q$, together with the $g$-communicability between $u$ and $v$. 
The presence of the mixed term $[g(Q)]_{uv}$ shows that, as in the directed case \eqref{e:directed_subgraph}, the edge subgraph centrality departs from a purely node-level score defined based on the centrality of the nodes in $\xi$, as it also requires knowledge of how well these two nodes communicate. 
Looking at the $f$-total communicability, instead, we can see a stronger connection between the line graph $L(G)$ and $G_Q$. Indeed, the expression for the $f$-total communicability of $\xi=\{u,v\}$ in \eqref{e:undirected_tc} is exactly the mean of the $f$-total communicabilities of~$u$ and~$v$, applied to the matrix $Q-2I$. Note that in the case of the exponential-based total communicability we have
\[
f(Q-2I)\1 = e^{-2}e^Q\1
\]
and therefore the total communicability of $\xi$ in $L(G)$ reduces, up to a scaling factor, to the mean of the total communicabilities of $u$ and $v$ in $G_Q$.

\subsubsection{Is $Q$ really needed for total communicability?}
It is natural to wonder how the total communicability of nodes in~$L(G)$ differs from that of the nodes in~$G$. Clearly, these are identical if the graph is $2$-regular. 
For other graphs, on the other hand, would using the mean of $[f(A)\1]_u$ and $[f(A)\1]_v$ as the centrality of $\xi$ lead to a substantially different ranking compared to edge total communicability $[f(W)\1]_\xi$?

The key difference between these two approaches lies in how information flows; in the standard graph it passes from node to node, while in the line-graph it passes from edge to edge. For example, star graphs can be seen as highly centralised, with one hub and several  leaves. Yet, from the line-graph perspective, they behave as fully connected structures since each edge connects directly with every other edge.

\begin{figure}
\begin{subfigure}{.49\textwidth}
\tikzgraphsettings
\begin{tikzpicture}
\def\m{5}
\def\cliqueheight{1}
\node (node1) at (0:\cliqueheight) {};
\foreach \i in {2,...,\m} {
	\node (node\i) at ({(\i-1)*360/\m}:\cliqueheight) {};
}
\foreach \i in {1,...,\m} {
	\foreach \j in {1,...,\m} {
        \ifnum\i=\j\else\draw[black!50] (node\i) to (node\j);\fi
	}
}
\draw[thick, black] (node3) to (node4);

\node[empty] at (-\cliqueheight-0.02,0) {\color{black}$\xi_{\mathrm c}$};

\node[empty, anchor=center] at (0,-\cliqueheight-0.4) {\color{black}\small$\underbrace{\hbox to \cliqueheight cm{}\hbox to \cliqueheight cm{}}_{\text{\small $q$ nodes}}$};

\def\n{7}
\def\starheight{1.5}

\begin{scope}[xshift=2cm]
\node (s0) at (0,0) {};
\foreach \i in {1,...,\n} {
    \node (s\i) at (1,{(\n/2-\i+0.5)*(\starheight-0.17) / (\n/2-0.5)}) {};
    \draw[black!50] (s0) to (s\i);
}
\draw[thick,black] (s0) to (s1);
\node[empty] at (.3,.8) {\color{black}$\xi_{\mathrm s}$};

\node[empty, anchor=west] at (1.3,0) {\color{black}\small$\left.\vbox to \starheight cm{}\right\}\text{\small $p$ nodes}$};

\draw[black!50] (s0) to (node1);
\end{scope}
\end{tikzpicture}
\caption{A $q$-clique connected to a $p$-star via a bridge. The edges~$\xi_{\mathrm  c}$ (in the clique) and~$\xi_{\mathrm  s}$ (in the star) are highlighted.}
\label{f:clique_star}
\end{subfigure}%
\hfill
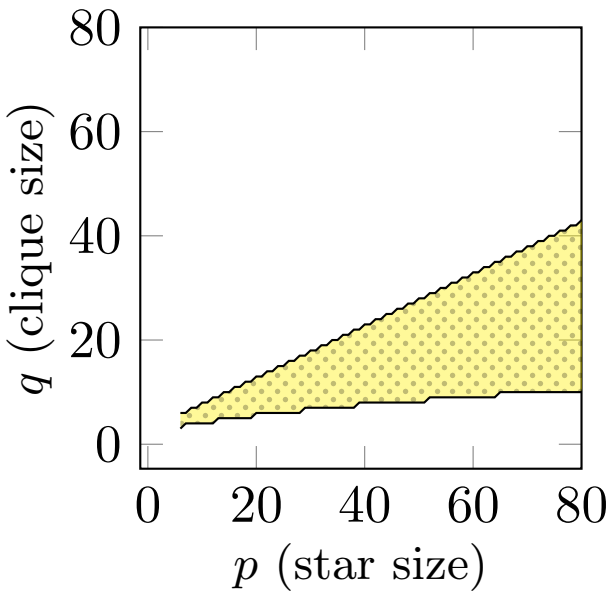
\begin{subfigure}{.47\textwidth}%
\centering
 \begin{tikzpicture}
\begin{axis}[
    width=4.5cm, height=4.5cm,
    xlabel={\small$p$ (star size)},
    ylabel={\small$q$ (clique size)},    
    xlabel style={yshift=1mm,}, 
    ylabel style={yshift=-1.5mm,},
     ymax=80, xmax=80,
    ]
\addplot[name path=curveA] table {figures/sum_border.txt};
\addplot[name path=curveB] table {figures/line_border.txt};
\addplot[yellow, fill opacity=0.4] fill between[of=curveA and curveB];
\addplot[pattern=crosshatch dots, pattern color=black, opacity=0.5] fill between[of=curveA and curveB];
\end{axis}
\end{tikzpicture}
\caption{Values of $p$ and $q$ such that the edges $\xi_{\mathrm c}$ and $\xi_{\mathrm  s}$ are ranked in opposite order according to $\gamma_{\mathrm{line}}$ and $\gamma_{\mathrm{mean}}$.}   
\label{f:yellow_submarine}
\end{subfigure}%
\caption{Comparison between $\gamma_{\mathrm{line}}$ (a line-graph-based centrality) and $\gamma_{\mathrm{mean}}$ (the mean of the endpoint node centralities). For the values of $p$ and $q$ highlighted in~(\ref{f:yellow_submarine}), the edges in the clique are ranked higher than those in the star according to $\gamma_{\mathrm{mean}}$, whereas $\gamma_{\mathrm{line}}$ ranks the star edges higher.}
\end{figure}

With this in mind, we can construct a graph which accentuates the difference between the two approaches. Consider a graph $G$ made of a complete graph (a \textit{clique}) with $q>2$ nodes connected, via one edge, to the centre of a star with $p$ leaves; \cref{f:clique_star} shows an example of this construction with $q=5$ and $p=7$. 
For any edge $\xi=\{u,v\}$ in $G$, we define 
\[
\gamma_{\mathrm{mean}}(\xi) := \dfrac{[e^{A}\1]_u + [e^{A}\1]_v}{2}
\quad \text{ and }\quad 
\gamma_{\mathrm{line}}(\xi) := [e^{W}\1]_\xi = e^{-2} \dfrac{[e^{Q}\1]_u + [e^{Q}\1]_v}{2}.
\]
Let $\xi_{\mathrm c}$ be one of the edges in the complete graph not connected to the node linked to the centre of the star, and let $\xi_{\mathrm s}$ be one of the star's edges; cf. \cref{f:clique_star}. The first terms in the Taylor expansions of $e^A$ in $\gamma_{\mathrm{mean}}(\xi_{\mathrm c})$ and $\gamma_{\mathrm{mean}}(\xi_{\mathrm s})$ yield the following expressions
\[
\begin{aligned}
\gamma_{\mathrm{mean}}(\xi_{\mathrm c}) &= 1+ (q-1)&&\!\!\!\!\!\!+\frac{1}{2} (q^2-2q+2)+\cdots \\
\gamma_{\mathrm{mean}}(\xi_{\mathrm s}) &= 1+ \frac{1}{2}(p+2)&&\!\!\!\!\!\!+\frac{1}{4}(2p+q+1)+\cdots. \\
\end{aligned}\]
Note that the second-order term is quadratic in $q$ for $\gamma_{\mathrm{mean}}(\xi_{\mathrm c})$, and linear in $p$ for $\gamma_{\mathrm{mean}}(\xi_{\mathrm s})$, reflecting the stronger connectivity of the clique at the node level.

From the line-graph perspective, on the other hand, the situation is reversed, since $\xi_{\mathrm s}$ is connected to every other edge of the star, whereas $\xi_{\mathrm c}$ is only adjacent to  $2q-4$ other edges in $L(G)$, which constitutes just a fraction of the $q(q-1)/2$ edges of the clique. This can be appreciated by once again looking at  the Taylor expansion of $e^A$ in $\gamma_{\mathrm{line}}$, where the second-order term for~$\gamma_{\mathrm{line}}(\xi_{\mathrm s})$ is now quadratic in $p$. Indeed, it holds 
\[
\begin{aligned}
\gamma_{\mathrm{line}}(\xi_{\mathrm c}) &= 1+(2q-4)\!\!\!\!\!&&+(2q^2-8q+9)+\cdots \\
\gamma_{\mathrm{line}}(\xi_{\mathrm s}) &= 1+ p&&+\frac{1}{2}(p^2+q-1)+\cdots. \\
\end{aligned}
\]
This behaviour is directly reflected in the rankings; for a significant portion of the values of $q$ and $p$, it turns out that $\xi_{\mathrm c}$ and $\xi_{\mathrm s}$ are ranked in opposite order according to $\gamma_{\mathrm{line}}$ and $\gamma_{\mathrm{mean}}$, as illustrated in \cref{f:yellow_submarine}.

This example thus shows that the two approaches (using $Q$, as induced by the centrality defined on the line graph, or using $A$) can return different results.
Compared to the directed case, the edge total communicability centrality exhibits a less trivial relationship with node properties, but we emphasise that it still reduces to a combination of node-level quantities, though on $G_Q$.

\subsubsection{The directed line graph construction for undirected graphs.} 

When we introduced line graphs, in \cref{r:undirected_is_double_directed} we emphasised the difference between $L(G)$---the line graph of an undirected graph $G$---and $L(\vec G)$, i.e., the directed line graph of the digraph $\vec G$ constructed by considering each edge in $G$ as a pair of reciprocal directed edges. Although s$L(G)$ and $L(\vec{G})$ are different in size, they ultimately represent edges of the same underlying graph. In this section we investigate similarities of the centralities introduced using the two approaches. To this end, we will consider an undirected edge $\xi = \{u,v\}$ in $G$ and its two corresponding edges $\vec\xi =(u,v)$ and $\lvec{\xi} = (v,u)$ in~$\vec G$.
For subgraph centrality, \cref{c:main_centrality_directed}, together with symmetry of $A$, gives
\[
\bigl[f(\vec W)\bigr]_{\vec\xi\vec\xi} = f(0)+\Delta_{0}f(A)_{vu} =  f(0)+\Delta_{0}f(A)_{uv} = \bigl[f(\vec W)\bigr]_{\lvec{\xi}\lvec{\xi}}.
\]
This results in a well-defined measure for the undirected edge $\{u,v\}$, which however differs from the one obtained via the undirected line graph; see  \cref{c:main_centrality_undirected}. Which of the two is more meaningful depends on how the edge-to-edge information flow is modelled in the network.
In the case of total communicability, on the other hand, the scores of an edge $\xi=(u,v)$ and of its reverse $\lvec{\xi}=(v,u)$ in $\vec G$ are different in general, since, by  \cref{c:main_centrality_directed}, they are equal to the total communicabilities of their target nodes, which are different. This thus results in a centrality measure that does not reflect the fact that the original underlying network is undirected. 

Even though directed line graphs may not be the most suitable for defining centrality in undirected graphs, we want to remark that this construction is central to the study of nonbacktracking measures and related concepts; see, e.g., \cite{ArrHigNof2020} and references therein.

\subsection{Edge eigenvector centrality}
So far, we have explored the connections between edge centrality measures based on matrix functions and the corresponding node-level quantities. In the following we derive relations for eigenvector centrality~\cite{Bonacich1987}, whose definition is given below.
\begin{remark}
    Similar results to the ones we describe in this section have been obtained in the literature for the edge PageRank centrality. We refer the interested reader to~\cite{KimSonJeo2010,CCMR2015,CMPR2018,KucWasSki2022} and references therein.  
\end{remark}
\begin{definition}\label{d:eig_centrality}
For a connected graph (resp., strongly connected digraph) with adjacency matrix~$M$, its  \textit{eigenvector centrality} vector, denoted by $\ec M$, is the unique positive eigenvector 
such that $\|\ec M\|_2=1$ and $M\ec M=\rho(M)\ec M$. 
\end{definition}

\looseness-1
This definition is well posed thanks to the Perron-Frobenius Theorem; see, e.g., \cite[Theorem~8.4.4]{HorJon2012}. 
In the context of line graphs, the following lemma ensures that a measure of edge eigenvector centrality is well-defined whenever the one for nodes is. 

\begin{lemma}[{\cite[Sec.~1.2 and Thm.~10.4]{BeiBag2021}}]\label{l:LGconnected_if_Gis}
If an undirected graph~$G$ is connected, then the corresponding line graph~$L(G)$ is connected too. Similarly, if a directed graph~$\vec G$ is strongly connected, then also~$L(\vec G)$ is strongly connected.
\end{lemma}

The following result covers the directed case and shows the relation between edge eigenvector centrality and node eigenvector centrality. \cref{l:LGconnected_if_Gis} ensures the existence, uniqueness, and positivity of the eigenvector centrality vector $\ec\Wdir$ whenever $\vec G$ is strongly connected.
\begin{theorem}\label{t:eigenvector_directed}
Let $\vec{G}$ be a strongly connected digraph with adjacency matrix $\vec A$, node eigenvector centrality vector  $\ec{\vec A}$, and target matrix $T$. Let $L(\vec G)$ be the associated line graph and $\Wdir$ be its associated adjacency matrix. Then, the eigenvector centrality vector $\ec\Wdir$ of $L(\vec G)$ is such that 
\[
[\ec\Wdir]_\xi = \dfrac{\ec{\vec A}_v}{\|T^\top \ec{\vec A}\|_2},
\]
for all edges $\xi = (u,v)$.
\end{theorem}
\begin{proof}

By definition of eigenvector centrality and by \cref{p:basic_dir}, we have that 
\[
\rho(\vec{A})\ec{\vec A} = \vec A\ec{\vec A}= ST^\top \ec{\vec A}.
\]
Multiplying both sides by $T^\top$ and setting $\bm{y}=T^\top \ec{\vec A}>0$, we obtain
\[
\rho(\vec{A})\bm{y} = T^\top S\bm{y} = \vec{W}\bm{y}.
\]
By \cref{l:Flanders} we have that $\rho(\vec{A}) = \rho(\vec{W})$, thus $\bm{y}$ is the dominant eigenvector of $\vec{W}$ and, consequently, the eigenvector centrality vector is $\ec\Wdir=\bm y/\|\bm y\|_2$.
\end{proof}

In the undirected case,  edge eigenvector centrality was independently introduced under the term \emph{eigenedge} by \cite{Huang2x2019} and \cite{BroLeh2019}. Moreover, a high correlation between the eigenvector centrality of an edge $\xi$ and the eigenvector centrality of its endpoints~$u$ and~$v$ on $G$ is empirically noted in \cite{BroLeh2019}. Here we formalise this intuition, deriving an exact correspondence between the edge- and node-based centralities, once again involving the matrix $Q$ instead of $A$.
Following \cref{ss:centrality_undirected}, we interpret $Q$ as the adjacency matrix of the undirected graph $G_Q$. Clearly, $G$ is connected if and only if $G_Q$ is. Under this hypothesis, we can define the eigenvector centrality vector~$\ec Q$; cf.~ \cref{d:eig_centrality}. The following result formalises the relationship between $\ec Q$ and~$\ec W$. 
\begin{theorem}\label{t:eigenvector_undirected}
Let $G$ be a connected graph with signless Laplacian $Q$. Let $L(G)$ be the corresponding undirected line graph and let $W$ be its adjacency matrix. 
Then for any edge $\xi = \{u,v\}$ in $G$ it holds that 
\[
\ec{W}_\xi =\dfrac{ \ec Q _ u + \ec Q _ v }{\|B^\top\ec{ Q}\|_2}>0.
\]
\end{theorem}
\begin{proof}
By \cref{d:eig_centrality} and \cref{p:basic_undir}, it holds 
\[
\rho(Q)\ec{Q} = Q\ec{Q}= BB^\top \ec{ Q}.
\]
Multiplying by $B^\top$ both sides of the above and setting $\bm y=B^\top\ec{ Q}>0$ 
yields
\[
\rho(Q)\bm y =  B^\top B\bm y = (W+2I)\bm y.
\]
By \cref{l:Flanders} we have that $\rho(Q)=\rho(W)+2$, which allows us to rewrite the above as $W\bm y=\rho(W)\bm y$, showing that $\bm y$ is a dominant eigenvector of $W$. 
The edge eigenvector centrality is then $\ec W=\bm y/\|\bm y\|_2$. The conclusion then follows by \cref{d:incidence_matrix}.
\end{proof}


\section{Computational aspects and algorithms}\label{s:computational_aspects}

In this section we analyse the computational cost of computing edge subgraph centrality and edge total communicability in light of the identities in \cref{c:main_centrality_directed,c:main_centrality_undirected}. 
We also describe the algorithms used for the numerical experiments in \cref{s:experiments}.

\subsection{Edge subgraph centrality}
A standard way to compute $f$-subgraph centrality of the undirected line graph for a generic function $f$ is 
to compute the eigendecomposition of $W=V\diag(\lambda_1,\dots,\lambda_m) V^\top$, where $V$ is the matrix containing the normalised eigenvectors, construct $f(W)=V\diag(f(\lambda_1),\dots,f(\lambda_m)) V^\top$, and then extract its diagonal. Although more efficient methods can be devised if only a few of the largest   entries of $\diag(f(W))$ are needed (see, e.g., \cite{BagFenReiRod2014,FenMarReiRod2013}), computing all of them typically requires a time complexity of $\mathcal O(m^3)$ and
a memory cost of $\mathcal O(m^2)$ for an undirected graph with $m$ edges. 

In the directed case, where $\vec{W}$ is generally not diagonalisable, using the definition of matrix function to compute $f(\vec{W})$ is less stable or even completely unfeasible. Therefore, one has to rely on other methods, such as those based on the Schur decomposition; see, e.g., \cite{Higham2008} and references therein. Nevertheless, the asymptotic complexity of $f$-subgraph centrality can still be estimated as in the undirected case, i.e., $\mathcal O(m^3)$ in time and $\mathcal O(m^2)$ in memory.

Exploiting the relations identified in \cref{c:main_centrality_directed,c:main_centrality_undirected}, these computation and memory costs can be reduced significantly by shifting the application of matrix functions from an order-$m$ edge-level matrix ($\Wdir$ or $W$) to an order-$n$ node-level matrix ($\vec A$ or $Q$).  This is particularly useful in applications, since generally $m \gg n$ in real-world networks~\cite{newman2018networks}. 
Still, care should be taken in applying formulas~\eqref{e:directed_subgraph}
and~\eqref{e:undirected_subgraph}, as these involve divided differences of $f$. 
In what follows, we present our results for a general function $f$, assuming availability of a black-box routine for its computation on matrix arguments. However, we note that function-specific  algorithms could be designed for special choices of $f$, such as the resolvent or exponential. We refer the interested reader to~\cite{Higham2008} and references therein. 

We begin by observing that a direct application of the formula in \cref{d:divided_difference} is not advisable. Indeed, this would require forming the inverse of $Q$ or $\vec{A}$, which may be ill conditioned, or an algorithm for computing the derivative of~$f$, which may not be available. 
Our approach relies instead on the following proposition, that allows for a direct computation of the matrix-valued divided difference $\Delta_z f(X)$ for any $X\in\mathbb{R}^{n\times n}$ at the cost of  evaluating a single matrix function of size $2n$.

Note that a particular case of the following result, where $f=\exp$ and $z=0$, was proved in~\cite{AlmHigh2011}.

\begin{proposition} \label{p:divided_difference_trick} 
Let $X$ be a square matrix, and let $f$ be an analytic function defined on an open disc $\Omega$ centred at $0$ such that $\sigma(X+zI) \cup \{z\} \subset \Omega$. Then
\[
    f\begin{pmatrix}
        X+zI & I \\ 0 & zI
   \end{pmatrix}=
    \begin{pmatrix}
        f(X+zI) & \Delta_z f(X)  \\ 0 & f(z)I
   \end{pmatrix}\!.
\]
\end{proposition}
\begin{proof}
We first prove the identity for an arbitrary polynomial $p(x)$. Consider the matrix $\mathcal{M}$ and its $k$th powers for $k\geq 1$:
\begin{equation*}
   \mathcal{M} =  \begin{pmatrix}
        X & I \\ 0 & 0
   \end{pmatrix}, \quad
   \mathcal{M}^k =  \begin{pmatrix}
        X^k &  X^{k-1}  \\ 0 & 0
   \end{pmatrix}.
\end{equation*}
Let $\{c_k\}_{k=0}^r$ be the coefficients of the polynomial $q(x)=p(x+z)$.
Then
\begin{equation*}
    q(\mathcal{M}) = 
    \begin{pmatrix}
        \sum\limits_{k=0}^r c_k X^k & \sum\limits_{k=1}^{r} c_{k} X^{k-1} \\ 0 & c_0I
   \end{pmatrix}=
    \begin{pmatrix}
        q(X) & \Delta_0 q(X)  \\ 0 & q(0)I
   \end{pmatrix}.
\end{equation*}
Substituting $q(\mathcal{M})=p(\mathcal{M}+zI)$ and recalling that $\Delta_0 q(X)=\Delta_z p(X)$, as in~\eqref{e:Dzf_D0g}, yields
\[
    p\begin{pmatrix}
        X+zI & I \\ 0 & zI
   \end{pmatrix}=
    \begin{pmatrix}
        p(X+zI) & \Delta_z p(X)  \\ 0 & p(z)I
   \end{pmatrix},
\]
which proves the identity for polynomials. For a general analytic function $f$, let~$\{p_r\}_{r=0}^\infty$ denote its Taylor polynomials at $0$. The condition $\sigma(X+zI)\cup\{z\}\subset\Omega$ ensures convergence of the Taylor series and of its derivatives, so that
\[
p_r(X+zI)\to f(X+zI),\qquad
p_r(z)\to f(z),\quad\text{ and }\quad
\Delta_zp_r(X)\to\Delta_zf(X).
\]
Taking the limit in the polynomial identity proves the result.
\end{proof}

\begin{algorithm}[t]
\caption{Edge $f$-subgraph centrality for undirected graphs.}
\label{a:subgraph_undirected}
\begin{algorithmic}
\Require $Q\in\mathbb{R}^{n \times n}$ signless Laplacian matrix
\State \hh{18pt} $\mathcal{M}\gets\begin{pmatrix}
        Q-2I & I \\ 0 & -2I
   \end{pmatrix}$
\Compute $F=\Delta_{-2} f(Q)$ as the upper-right $n\times n$ block of $f(\mathcal{M})$
\ForAll{$\xi=\{u,v\}\in E$}
    \State $c_\xi \gets f(-2) + F_{uu}+F_{vv}+2F_{uv}$
\EndFor
\State\Return $\mathbf{c}=(c_\xi)\in\mathbb{R}^m$ vector of edge $f$-subgraph centrality 
\end{algorithmic}
\end{algorithm}
\begin{algorithm}[t]
\caption{Edge $f$-subgraph centrality for directed graphs.}
\label{a:subgraph_directed}
\begin{algorithmic}
\Require $\vec{A}\in\mathbb{R}^{n \times n}$ adjacency matrix
\State \hh{18pt} $\mathcal{M}\gets\begin{pmatrix}
        \vec{A} & I \\ 0 & 0
   \end{pmatrix}$
\Compute $F=\Delta_{0} f(\vec{A})$ as the upper-right $n\times n$ block of $f(\mathcal{M})$
\ForAll{$\xi=(u,v)\in\vec E$}
    \State $c_\xi \gets f(0) + F_{vu}$
\EndFor
\State\Return{$\mathbf{c}=(c_\xi)\in\mathbb{R}^m$ vector of edge $f$-subgraph centrality}
\end{algorithmic}
\end{algorithm}

This result, together with \cref{c:main_centrality_undirected}, leads to \cref{a:subgraph_undirected}, which describes the steps for  
the computation of the edge subgraph centrality in the undirected case. 
In it, the $2n\times 2n$ matrix $\mathcal{M}$ is formed according to \cref{p:divided_difference_trick}. The divided difference $\Delta_{-2} f(Q)$ is then  obtained as the upper-right block of $f(\mathcal{M})$, from which the edge subgraph centralities $[f(W)]_{\xi\xi}$ can be readily computed via identity~\eqref{e:undirected_subgraph}. As mentioned earlier, an immediate advantage of this approach is that the order-$m$ matrices $W$ and $f(W)$ are never built or stored.
Similarly, \cref{p:divided_difference_trick}, together with \cref{c:main_centrality_directed}, yields \cref{a:subgraph_directed}, which handles the computation of subgraph centrality in the directed case.
Here, the matrix $\mathcal{M}$ is built with the adjacency matrix $\vec A$ of the directed graph, following the results in \cref{t:main_matrix_directed}.

\subsection{Total communicability}
\label{s:computational:tc}

The $f$-total communicability (resp., the $f$-broad\-cast and $f$-receive centrality) of nodes in a line graph (resp., directed line graph) can normally be computed significantly faster than the respective edge $f$-subgraph centrality.
This efficiency stems from the fact that these measures require the computation of the action of a matrix function on a vector rather than the evaluation of a full matrix function. For a generic matrix function, we can approximate $f(M)\mathbf{1}$ using a polynomial Krylov subspace method (see, e.g., \cite{FroSim2008}) with a cost in time (per step) that is typically dominated by the cost of performing a matrix-vector product with $M$, and a storage cost (after $k$ steps) dictated by the necessity of storing the orthonormal basis of the $k$-th Krylov subspace $\mathcal{K}_k(M,\mathbf{1}):=\matspan\{\mathbf{1},M\mathbf{1}, \dots, M^{k-1}\mathbf{1}\}$ generated via the Lanczos or Arnoldi process \cite{saad2003}.
By \cref{p:basic_dir,p:basic_undir},  for any vector $\bm{x}\in\mathbb{R}^m$, we have that   $W \bm{x} = B^\top (B\bm{x}) - 2\bm{x}$ and $\vec{W}\bm{x}=T^\top (S\bm{x})$, thus resulting in a cost of $\mathcal O(m)$, since $B,T,S\in\mathbb{R}^{n\times m}$ are sparse with either $2m$ or $m$ nonzero entries. 
Therefore $f(W)\1$ or $f(\vec{W})\1$ can be computed at a cost that can estimated as an $\mathcal O(m)$ in time and $\mathcal O(m)$ in memory.

For specific functions such as $f=\exp$, dedicated matrix-free algorithms based on scaling and truncated Taylor series~\cite{AlmHigh2011} can be used in place of Krylov methods; these likewise rely only on matrix-vector products with $M$ (and $M^\top$), while requiring only a constant number of working vectors even in the non-symmetric case.


Crucially, Corollaries~\ref{c:main_centrality_directed} and \ref{c:main_centrality_undirected} allow us to project this problem into a smaller $n$-dimensional vector space. While the time complexity remains $\mathcal O(m)$ per step, our approach offers a memory advantage over the standard method on line graphs. Although storing the graph and the output naturally requires $\mathcal O(m)$ space, the \emph{additional} working memory needed for the iterative solver drops from $\mathcal O(m)$ to $\mathcal O(n)$ per basis vector. 
This can be particularly relevant in practical applications, since we have that  $m$ is at least $\mathcal O(n\log n)$ in practice. 
The pseudo-code for our proposed strategies can be found in 
\cref{a:tc_undirected}, for the undirected case, and in \cref{a:tc_directed} for the directed case.


\begin{algorithm}[ht]
\caption{Edge $f$-total communicability for an undirected graph.}
\label{a:tc_undirected}
\begin{algorithmic}
\Require $Q\in\mathbb{R}^{n \times n}$ signless Laplacian matrix
\Compute $\mathbf{z} = f(Q-2I) \1$ 
\ForAll{ $\xi=\{u,v\}\in \vec E$}
    \State $c_\xi \gets   (z_{u}+z_{v})/2$    
\EndFor
\State\Return $\mathbf{c}=(c_\xi)\in\mathbb{R}^m$ vector of edge $f$-total communicability
\end{algorithmic}
\end{algorithm}
\begin{algorithm}[ht]
\caption{Edge $f$-broadcast and $f$-receive centrality 
for a directed graph.}
\label{a:tc_directed}
\begin{algorithmic}
\Require $\vec{A}\in\mathbb{R}^{n \times n}$ adjacency matrix
\Compute $\mathbf{z} = f(\vec{A}) \1$ and $\mathbf{w} = f(\vec{A}^{\,\top}) \1$ 
\ForAll{$\xi=(u,v)\in E$}
    \State $b_\xi \gets   z_{v}$ 
    \State $r_\xi \gets   w_{u}$ 
\EndFor
\State \Return  $\mathbf{b}=(b_\xi)\in\mathbb{R}^m$ vector of edge $f$-broadcast centrality,\\ $\hphantom{\textbf{return }}\mathbf{r}=(r_\xi)\in\mathbb{R}^m$ vector of edge $f$-receive centrality   
\end{algorithmic}
\end{algorithm}

In \cref{tab:alg_summary} we summarise the computational complexity of the methods presented in this section. Here and in the following, \texttt{LG} is used to denote the standard method that uses the adjacency matrix of a (possibly directed) line graph. 


\begin{table}[t]
\caption{Asymptotic complexity (time and working memory) for computing edge $f$-subgraph centrality and $f$-total communicability on a graph or digraph $G=(V,E)$, with $|V|=n$ and $|E|=m$. Our approach (Algorithms~\ref{a:subgraph_undirected}--\ref{a:tc_directed}) is compared with the baseline \texttt{LG} (Line Graph) approach.}\par\vspace{-.5\baselineskip}
    \centering
    \begin{tabular}{l@{\quad}cc}
    \toprule
    \multirow{3}*{Edge subgraph centrality} & \texttt{LG} & \cref{a:subgraph_directed,a:subgraph_undirected} \\
    \cmidrule{2-3}
     & $\mathcal O(m^3)$ in time & $\mathcal O(n^3)$ in time \\
     & $\mathcal O(m^2)$ in memory & $\mathcal O(n^2)$ in memory \\
    \midrule
    \multirow{3}*{Edge total communicability} & \texttt{LG} & \cref{a:tc_directed,a:tc_undirected} \\
    \cmidrule{2-3}
     & $\mathcal O(m)$ in time & $\mathcal O(m)$ in time \\
     & $\mathcal O(m)$ in memory & $\mathcal O(n)$ in memory \\
     \bottomrule
    \end{tabular}
    \label{tab:alg_summary}
\end{table}


\begin{remark} 
Although Algorithms~\ref{a:subgraph_undirected}--\ref{a:tc_directed} implement results from algebraic identities, the returned vectors may differ numerically from those obtained by computing $\texttt{diag}(f(M))$ and $f(M)\1$ with $M\in\{W,\vec{W}\}$. While these differences are usually small in practice, they may cause the centrality vectors obtained by our methods to produce different rankings from the ones obtained with \texttt{LG} by working on $W$ and~$\Wdir$ directly; see \cref{ss:isim} below. 
\end{remark}


\section{Numerical experiments}\label{s:experiments}

In this section, we test Algorithms~\ref{a:subgraph_undirected}--\ref{a:tc_directed} on a dataset of synthetic and real-world networks. Our experiments focus on centralities induced by $f=\exp$, as this is one of the most widely used functions in network science~\cite{EstRod2005,BenKly2013,BenEstKLy2013}.

All experiments were run in Python~3.12.15 on a MacBook Pro equipped with an Apple M1 Pro chip and 16\,GB of RAM. Our algorithms are compared against the baseline \texttt{LG} (Line Graph) approach, which consists of directly evaluating $\diag f(W)$ and $f(W)\1$ in the undirected case, and $\diag f(\Wdir)$, $f(\Wdir)\1$, and $f(\Wdir^\top)\1$ in the directed case (see \cref{s:computational_aspects}).


In both the line-graph and our approaches, all matrix function computations (for $f=\exp$) were carried out using routines from the \verb|scipy| library: \verb|expm| for subgraph centrality (where the full matrix $f(M)$ is needed), and \verb|expm_multiply| for total communicability (where only the action $f(M)\mathbf{v}$ on a vector $\mathbf{v}$ is needed). Rather than a Krylov subspace method, \verb|expm_multiply| implements the scaling and truncated Taylor series algorithm of~\cite{AlmHigh2011}; nevertheless, it is fully matrix-free, so its runtime is still governed by matrix-vector products and its working memory scales linearly with the dimension of the underlying space ($\mathcal{O}(n)$ for our algorithms versus $\mathcal{O}(m)$ for \texttt{LG}). Specifically, for the \texttt{LG} approach to total communicability, we ensured that the matrix-vector multiplications by $W$ and $\Wdir$ (and their transposes) performed by \verb|expm_multiply| were implemented leveraging the decompositions of \cref{p:basic_dir,p:basic_undir}, as described in \cref{s:computational:tc}.



\subsection{Real-world networks}

In this series of experiments, we test Algorithms~\ref{a:subgraph_undirected}--\ref{a:tc_directed} on six real-world networks from the \emph{SuiteSparse Matrix Collection} \cite{SuiteSparse}. 
\cref{tab:real_world_net} summarises the properties of the networks in this dataset; we refer the interested reader to \cite{SuiteSparse} for a detailed description of each network. For all graphs considered, we removed all self-loops and kept only the largest (strongly) connected component.

\begin{table}
    \centering
    \caption{Networks and some of their properties; directed/undirected, number of nodes $(n)$, number of edges $(m)$, and number of nonzeros in their line graph (\texttt{nnz(LG)}).}
    \begin{tabular}{lcccc}
    \toprule
    Network & Type & $n$ & $m$ & $\texttt{nnz(LG)}$\\
    \midrule
    \texttt{journals}     & undirected   & 124  & 5972 & 1202620 \\
    \texttt{email}        & undirected   & 1133 & 5451 & 192830 \\
    \texttt{ca-GrQc}      & undirected   & 4158 & 13422 & 455838\\
    \midrule
    \texttt{harvard500}   & directed   & 335  & 1906 & 21486 \\
    \texttt{roget}        & directed   & 904  & 4830 & 33683 \\
    \texttt{p2p-Gnutella09} & directed  & 2624 & 10776 & 46914
 \\
    \bottomrule
    \end{tabular}
    \label{tab:real_world_net}
\end{table}

\begin{table}
\caption{Runtime, memory usage, and computational error for edge $f$-subgraph centrality, with $f=\exp$, comparing our approach (Algorithms~\ref{a:subgraph_undirected} and~\ref{a:subgraph_directed}) against the line graph (\texttt{LG}) baseline. The best results are highlighted in bold.}\label{tab:real_world_subgraph}\par\vspace{-.5\baselineskip}
    \centering\small
    \begin{tabular}{l@{}ccccc@{}ccc}     
    \toprule
        \multirow{2}*{Network} & \multirow{2}*{$n$} & \multirow{2}*{$m$} & \multicolumn{2}{c}{time (s)} && \multicolumn{2}{c}{memory (MB)} & \multirow{2}*{error}\\
        \cline{4-5}\cline{7-8}\\[-2.5ex] & &  & \texttt{LG} & \texttt{ours}  && \texttt{LG} & \texttt{ours} \\[-.3ex]
    \midrule
    \texttt{journals}  & 124 & 5972 & 14.60 & \textbf{0.09} && 2177.17 & \textbf{3.88} & $3\times10^{-13}$\\
     \texttt{email}  & 1133 & 5451 & 10.72 & \textbf{0.95} && 1813.90 & \textbf{323.33} & $2\times10^{-12}$\\
      \texttt{ca-GrQc} &  4158  & 13422 & 153.29 & \textbf{35.41} && 10996.31 & \textbf{4353.35} & $4\times10^{-13}$\\
      \midrule
       \texttt{harvard500} & 335 & 1906 & 0.40 & \textbf{0.05} && 221.85 & \textbf{28.30} & $3\times10^{-13}$\\
      \texttt{roget} & 904 & 4830 & 5.66 & \textbf{0.36} && 1424.18 & \textbf{205.86} & $3\times10^{-14}$\\
      \texttt{p2p-Gnutella09\,\,} & 2624 & 10776 & 52.32 & \textbf{6.34} && 7088.19 & \textbf{1733.85} & $1\times10^{-14}$\\
      \bottomrule
    \end{tabular}
\end{table}

\begin{table}
\caption{Runtime, memory usage, and computational error for edge $f$-total communicability, with $f=\exp$, comparing our approach (Algorithms~\ref{a:tc_undirected} and~\ref{a:tc_directed}) against the line graph (\texttt{LG}) baseline. The best results are highlighted in bold.}\label{tab:real_world_tc}\par\vspace{-.5\baselineskip}
    \centering\small
    \begin{tabular}{l@{}cccccccc}     
    \toprule
        \multirow{2}*{Network} & \multirow{2}*{$n$} & \multirow{2}*{$m$} & \multicolumn{2}{c}{time (s)} && \multicolumn{2}{c}{memory (MB)} & \multirow{2}*{error}\\
        \cline{4-5}\cline{7-8}\\[-2.5ex] & &  & \texttt{LG} & \texttt{ours}  && \texttt{LG} & \texttt{ours} \\[-.3ex]
    \midrule
    \texttt{journals}  & 124 & 5972 & 0.25 & \textbf{0.11} && 0.71 & \textbf{0.03} & $8\times10^{-15}$\\
     \texttt{email}  & 1133 & 5451 & 0.11 & \textbf{0.09} && 0.65 & \textbf{0.14} & $4\times10^{-15}$\\
      \texttt{ca-GrQc} &  4158  & 13422 & \textbf{0.19} & 0.24 && 1.56 & \textbf{0.50} & $7\times10^{-15}$\\
      \midrule
       \texttt{harvard500} & 335 & 1906 & 0.03 & \textbf{0.02} && 0.24 & \textbf{0.05} & $< 10^{-15}$\\
      \texttt{roget} & 904 & 4830 & \textbf{0.02} & \textbf{0.02} && 0.49 & \textbf{0.10} & $< 10^{-15}$\\
      \texttt{p2p-Gnutella09\,\,} & 2624 & 10776 & \textbf{0.04} & \textbf{0.04} && 1.26 & \textbf{0.32} & $< 10^{-15}$\\
      \bottomrule
    \end{tabular}
\end{table}

Our results are summarised in \cref{tab:real_world_subgraph,tab:real_world_tc}, where we report  the runtime, memory usage, and the relative 2-norm error between the centralities computed with our Algorithms~\ref{a:subgraph_undirected}--\ref{a:tc_directed} and the baseline \texttt{LG}. The runtimes are averaged over~$10$ iterations.
For edge subgraph centrality, the results in \cref{tab:real_world_subgraph} show that both the execution times and the memory consumption of \cref{a:subgraph_undirected,a:subgraph_directed} are significantly lower 
than those of \texttt{LG},  as expected from the discussion in \cref{s:computational_aspects}. 
The difference is especially noticeable in cases where $m$ is much larger than $n$, such as for the networks \texttt{journals} and \texttt{harvard500}, where $m \approx 50n$ and $m \approx 6n$, respectively.

Regarding $f$-total communicability and $f$-broadcast centrality, the results reported in \cref{tab:real_world_tc} show that, thanks to our implementation 
that avoids explicitly forming the adjacency matrix of the line graph, the standard approach \texttt{LG} performs comparably to \cref{a:tc_undirected,a:tc_directed} in terms of execution times. Nevertheless, our \cref{a:tc_undirected,a:tc_directed} have the  advantage of using less memory since they operate with lower-dimensional vectors compared to the baseline approach.
\begin{remark}
The formation of the input matrices $W$, $Q$, $B$ in the undirected case and $\Wdir$, $\vec A$, $S$, $T$ in the directed case, as well as the memory allocation for the output centrality vectors, are not included in the performance evaluation. This distinction is particularly relevant for \cref{a:tc_directed,a:tc_undirected}, where the additional $\mathcal O(n)$ working memory is small even compared to the $\mathcal O(m)$ output size.
\end{remark}

\subsection{Synthetic networks}
Here we measure the scalability of our approach by testing \cref{a:subgraph_undirected,a:tc_undirected} on a family of synthetic graphs of increasing size and/or density. 
%
The dataset is generated using the function \verb|gnm_random_graph(n,m)| from the NetworkX library \cite{networkx} but any other procedure capable of producing a graph with a controllable number of nodes and edges would work for the purposes of this section. This particular function generates instances of Erd\H{o}s--R\'enyi random undirected graphs with $n$ nodes and $m$ edges. All results are averaged over $10$ random instances. Similar results are obtained for \cref{a:subgraph_directed,a:tc_directed} in the directed case, which we do not report here.

\subsubsection{Networks of increasing size $n$}
We first consider networks with an increasing number of nodes $n$ ranging from $50$ to $500$ and a fixed average degree, which we set to $10$, to ensure a constant edges-to-nodes ratio. Indeed, with this choice, we obtain that $m=5n$ for all networks and thus the number of edges scales linearly with the size of the graph.

The results of this set of experiments are reported in \cref{fig:exec_time_memory_undir_size}. From the plots, we see that our algorithms are more efficient than the \texttt{LG} baseline approach both in terms of runtime and memory consumption.



\subsubsection{Networks of increasing density}

To further illustrate this behaviour, Figure~\ref{fig:exec_time_memory_undir_density} compares the two approaches on a family of synthetic Erd\H{o}s--R\'enyi graphs with a fixed number of nodes ($n=500$) and an increasing average degree, ranging from $5$ to $25$. The results in the plots align with the asymptotic time and working-memory complexities summarised in Table~\ref{tab:alg_summary}: the edge-centric computations of the baseline approach entail a significant growth in both runtime and memory consumption as the average degree increases. In contrast, the memory consumption of our approach remains unaffected by the increased network density. Likewise, the runtime of \cref{a:subgraph_undirected} remains nearly constant as the density grows, whereas that of \cref{a:tc_undirected} increases in line with its $\mathcal O(m)$ complexity.


\newcommand\plottwo[4][]{%
    \centering
    \begin{tikzpicture}
    \begin{semilogyaxis}[
        width=5.8cm, height=4.3cm,
        xlabel={\plottwoxlabel},
        ylabel={#4},
        xticklabel style ={font=\footnotesize},
        yticklabel style ={font=\footnotesize},
        xlabel style={yshift=1mm,font=\footnotesize}, 
        ylabel style={yshift=-1mm,font=\footnotesize},
        legend style={font=\footnotesize},
        legend pos=north west,
        #1,
        ]
    \addplot[very thick, mark=*, mplorange] table {figures/#2.txt};
    \addplot[color = mplblue, very thick, densely dotted, mark=triangle*, mark size = 2.5pt, mark options={solid}] table {figures/#3.txt};
    \addlegendentry{\texttt{LG}}
    \addlegendentry{\plottwoalgorithm}
    \end{semilogyaxis}
    \end{tikzpicture}%
}%

\begin{figure}
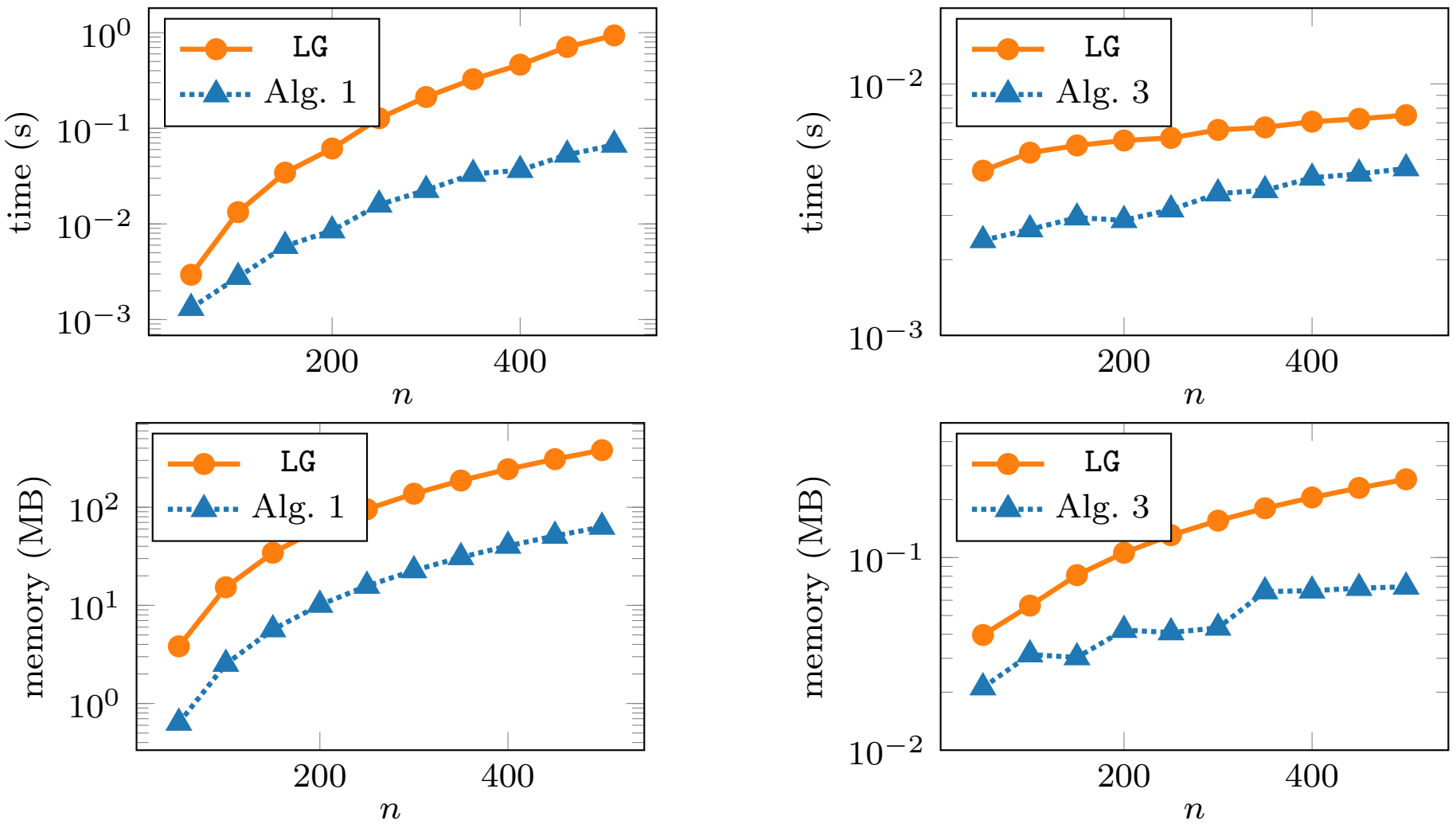

    \def\currentexperiment{undir_size}
    \def\plottwoxlabel{$n$}
    \begin{subfigure}{.48\textwidth}
        \def\plottwoalgorithm{Alg.~\ref{a:subgraph_undirected}}
        \plottwo{\currentexperiment_subgraph_time_line}{\currentexperiment_subgraph_time_ours}{time (s)}\par
        \plottwo{\currentexperiment_subgraph_memory_line}{\currentexperiment_subgraph_memory_ours}{memory (MB)}
        \caption{Subgraph centrality}
    \end{subfigure}\hfill
    \begin{subfigure}{.48\textwidth}
        \def\plottwoalgorithm{Alg.~\ref{a:tc_undirected}}
        \plottwo[ymin=0.001,ymax=0.02]{\currentexperiment_tc_time_line}{\currentexperiment_tc_time_ours}{time (s)}\par
        \plottwo[ymin=0.01,ymax=0.5]{\currentexperiment_tc_memory_line}{\currentexperiment_tc_memory_ours}{memory (MB)}%
        \caption{Total communicability}   
    \end{subfigure}%
    \caption{Runtime and memory usage for exponential edge subgraph centrality and total communicability. Our approach is compared against the \texttt{LG} baseline on a family of undirected Erd\H{o}s--R\'enyi graphs with an increasing number of nodes and a fixed average degree of $10$.}
    \label{fig:exec_time_memory_\currentexperiment}
\end{figure}

\begin{figure}
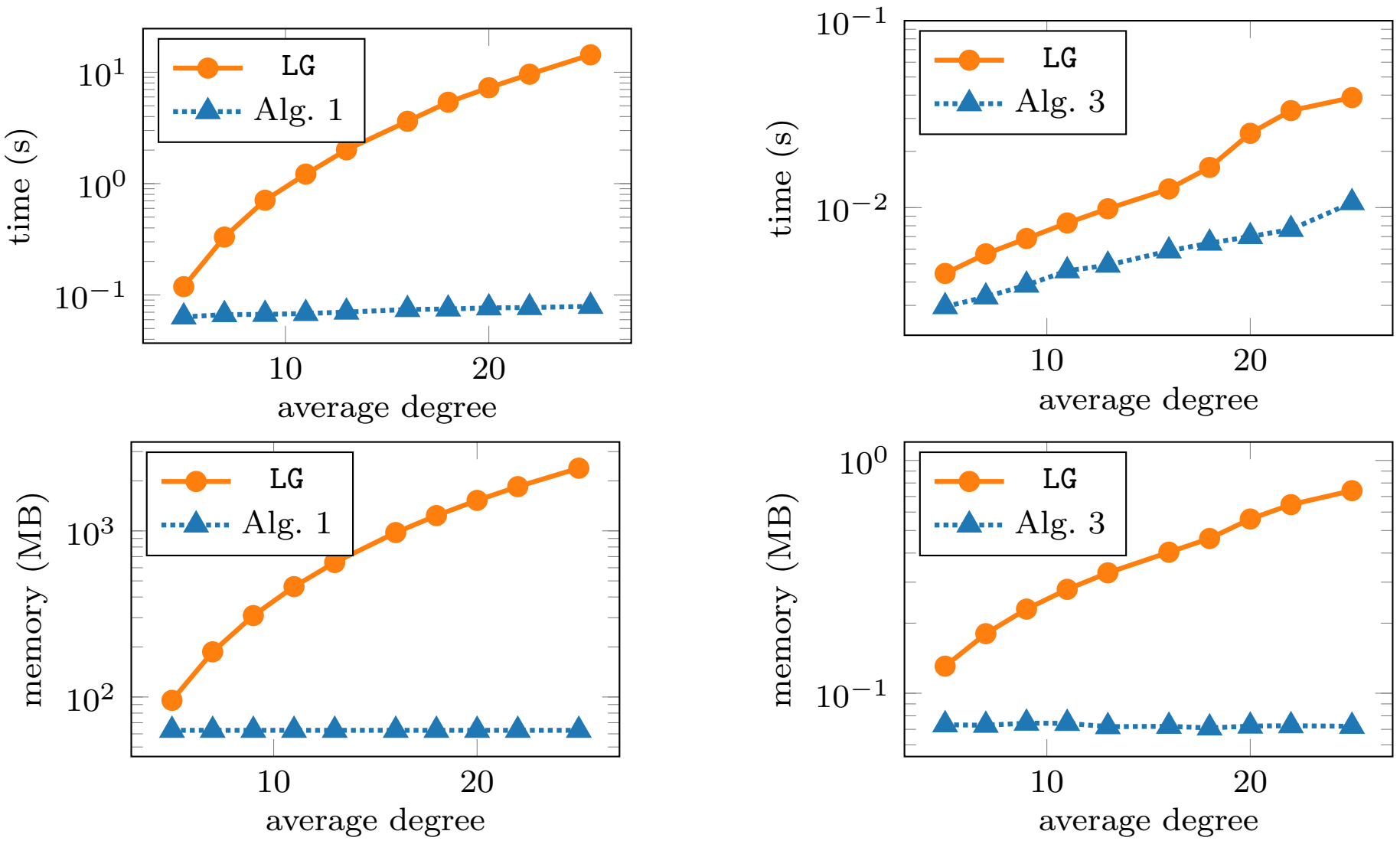

    \def\currentexperiment{undir_density}
    \def\plottwoxlabel{average degree}
    \begin{subfigure}{.48\textwidth}
        \def\plottwoalgorithm{Alg.~\ref{a:subgraph_undirected}}
        \plottwo{\currentexperiment_subgraph_time_line}{\currentexperiment_subgraph_time_ours}{time (s)}\par
        \plottwo{\currentexperiment_subgraph_memory_line}{\currentexperiment_subgraph_memory_ours}{memory (MB)}
        \caption{Subgraph centrality}
    \end{subfigure}\hfill
    \begin{subfigure}{.48\textwidth}
        \def\plottwoalgorithm{Alg.~\ref{a:tc_undirected}}
        \plottwo[ymax=0.1]{\currentexperiment_tc_time_line}{\currentexperiment_tc_time_ours}{time (s)}\par
        \plottwo[ymax=1.2]{\currentexperiment_tc_memory_line}{\currentexperiment_tc_memory_ours}{memory (MB)}%
        \caption{Total communicability}   
    \end{subfigure}%
    \caption{Runtime and memory usage for exponential edge subgraph centrality and total communicability. Our approach is compared against the \texttt{LG} baseline on a family of undirected Erd\H{o}s--R\'enyi graphs with a fixed number of nodes ($n=500$) and an increasing average degree.}
    \label{fig:exec_time_memory_\currentexperiment}
\end{figure}

\subsection{Effect of numerical errors on ranking}\label{ss:isim}

Finally, we analyse how the numerical errors of Algorithms~\ref{a:subgraph_undirected}--\ref{a:tc_directed} affect the resulting edge rankings. To do that, we consider the \emph{top-$k$ intersection similarity} ($\isim_k$), which is a metric that compares the first $k$ elements in two ranked lists, which may be different and/or ordered in a different way~\cite{isim_article}. This metric is often used in network science to quantify how strongly two centrality measures agree on which are the most important elements in a graph (see, e.g., \cite{BenKly2013,CipDurTud2021,TudHig2021}). When used in such a way, a value of $\isim_k=0$ implies that two centrality vectors produce the same exact rankings, while $\isim_k=1$ means that they completely disagree on which are the most important nodes in the graph.

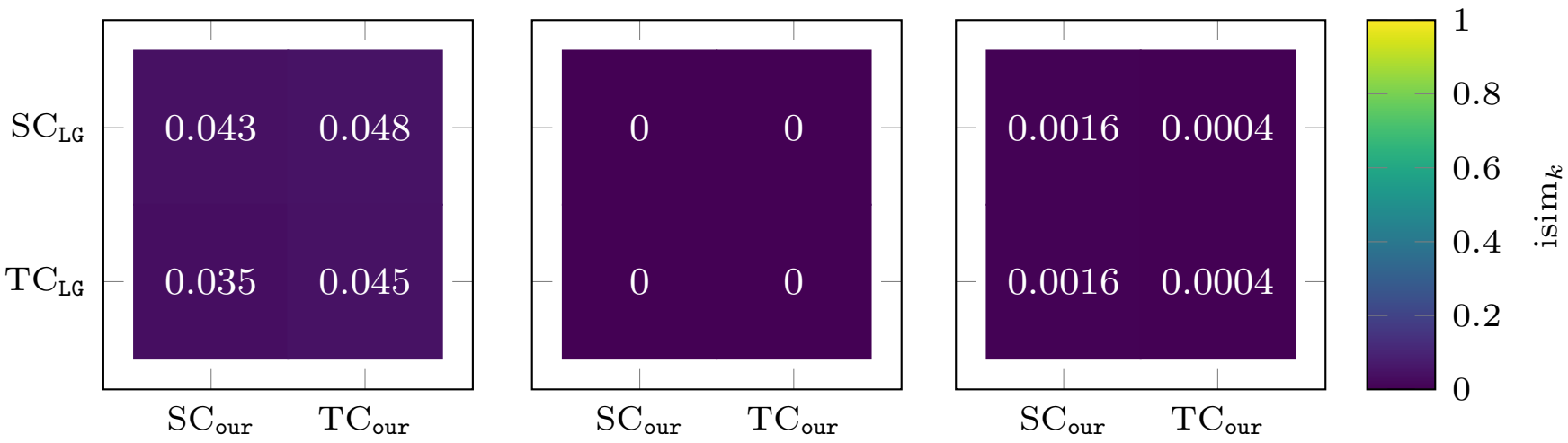
\begin{figure}
    \centering
    
    \pgfplotsset{heatcell/.style={
        matrix plot,
        point meta=explicit,
        nodes near coords={\pgfmathprintnumber[fixed,precision=4]{\pgfplotspointmeta}},
        nodes near coords align=center,
        nodes near coords style={text=white, font=\footnotesize, anchor=center}
    }}

    \begin{subfigure}{.24\textwidth}
        \centering
        \begin{tikzpicture}
        \begin{axis}[
            width=4.3cm,
            height=4.3cm,
            xtick={0,1},
            ytick={0,1},
            xticklabels={$\mathrm{SC}_{\text{\texttt{our}}}$,$\mathrm{TC}_{\text{\texttt{our}}}$},
            yticklabels={\llap{$\mathrm{SC}_{\text{\texttt{LG}}}$},\llap{$\mathrm{TC}_{\text{\texttt{LG}}}$}},
            tick label style={font=\scriptsize},
            colormap name=viridis,
            point meta min=0,
            point meta max=1]
        \addplot[heatcell]
            coordinates {
                (0,0) [0.043] (1,0) [0.048]

                (0,1) [0.035] (1,1) [0.045]
            };
        \end{axis}
        \end{tikzpicture}
        \caption{\texttt{journals}}
    \end{subfigure}
    \begin{subfigure}{.24\textwidth}
        \centering
        \begin{tikzpicture}
        \begin{axis}[
            width=4.3cm,
            height=4.3cm,
            ytick={0,1},
            yticklabels={,},
            xtick={0,1},
            xticklabels={$\mathrm{SC}_{\text{\texttt{our}}}$,$\mathrm{TC}_{\text{\texttt{our}}}$},
            tick label style={font=\scriptsize},
            colormap name=viridis,
            point meta min=0,
            point meta max=1]
        \addplot[heatcell]
            coordinates {
                (0,0) [0] (1,0) [0]

                (0,1) [0] (1,1) [0]
            };
        \end{axis}
        \end{tikzpicture}
        \caption{\texttt{email}}
    \end{subfigure}
    \begin{subfigure}{.24\textwidth}
        \centering
        \rlap{%
        \begin{tikzpicture}
        \begin{axis}[
            width=4.3cm,
            height=4.3cm,
            ytick={0,1},
            yticklabels={,},
            xtick={0,1},
            xticklabels={$\mathrm{SC}_{\text{\texttt{our}}}$,$\mathrm{TC}_{\text{\texttt{our}}}$},
            tick label style={font=\scriptsize},
            colorbar,
            colorbar style={
              ylabel={$\isim_k$},
              ylabel style={font=\scriptsize},
              yticklabel style={font=\scriptsize}
            },
            colormap name=viridis,
            point meta min=0,
            point meta max=1]
        \addplot[heatcell]
            coordinates {
                (0,0) [0.0016] (1,0) [0.0004]

                (0,1) [0.0016] (1,1) [0.0004]
            };
        \end{axis}
        \end{tikzpicture}}
        \caption{\texttt{ca-GrQc}}
    \end{subfigure}

    \caption{Top $k$ intersection similarity ($\isim_k$) for undirected graphs between the rankings induced by the vectors of $f$-subgraph centrality and $f$-total communicability, with $f(x)=\exp(x)$ and $k=\lceil m/10 \rceil$, computed with the line-graph-based approach ($\mathrm{SC}_{\text{\texttt{LG}}}$ and $\mathrm{TC}_{\text{\texttt{LG}}}$) and Algorithms \ref{a:subgraph_undirected} and \ref{a:tc_undirected} ($\mathrm{SC}_{\text{\texttt{our}}}$ and $\mathrm{TC}_{\text{\texttt{our}}}$).}
    \label{f:intersection_similarity_undirected}
\end{figure}

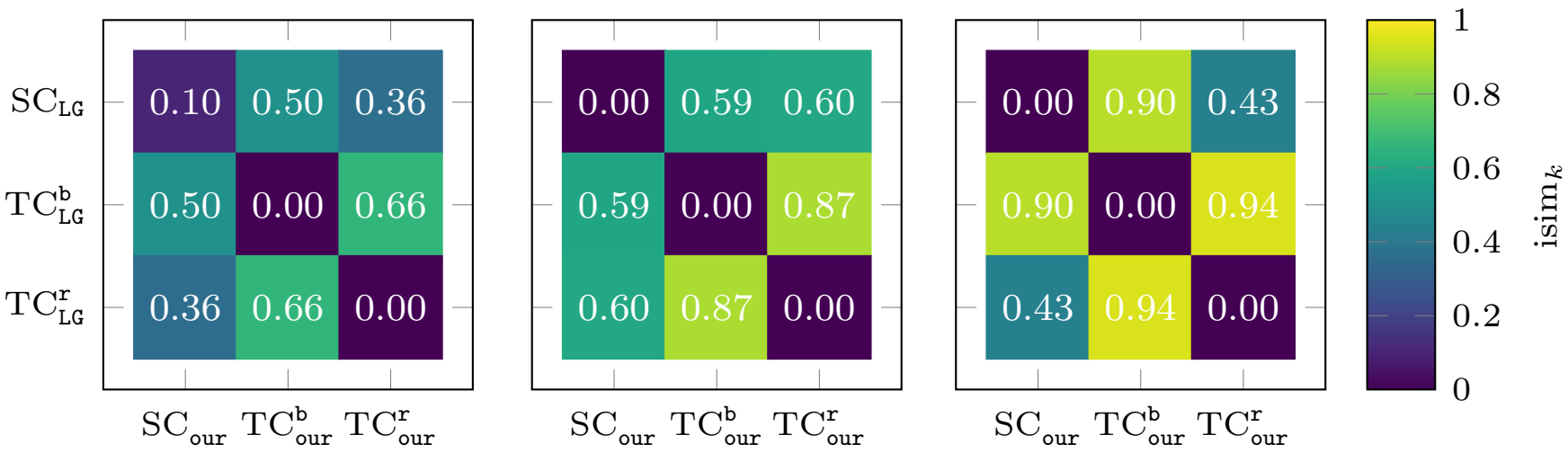
\begin{figure}
    \centering
    
    \pgfplotsset{heatcell/.style={
        matrix plot,
        point meta=explicit,
        nodes near coords={\pgfmathprintnumber[fixed,precision=2,zerofill]{\pgfplotspointmeta}},
        nodes near coords align=center,
        nodes near coords style={text=white, font=\footnotesize, anchor=center}
    }}

    \begin{subfigure}{.24\textwidth}
        \centering
        \begin{tikzpicture}

        \begin{axis}[
            width=4.3cm,
            height=4.3cm,
            xtick={0,1,2},
            ytick={0,1,2},
            xticklabels={$\mathrm{SC}_{\text{\texttt{our}}}^{\vphantom{\text{\texttt{b}}}}$, $\mathrm{TC}_{\text{\texttt{our}}}^{\text{\texttt{b}}}$, $\mathrm{TC}^{\text{\texttt{r}}\vphantom{\text{\texttt{b}}}}_{\text{\texttt{our}}}$},
            yticklabels={\llap{$\mathrm{SC}_{\text{\texttt{LG}}}$},\llap{$\mathrm{TC}^{\text{\texttt{b}}}_{\text{\texttt{LG}}}$},\llap{$\mathrm{TC}^{\text{\texttt{r}}}_{\text{\texttt{LG}}}$}},
            tick label style={font=\scriptsize},
            colormap name=viridis,
            point meta min=0,
            point meta max=1]
        \addplot[heatcell]
            coordinates {
                (0,0) [0.1015] (1,0) [0.5045] (2,0) [0.3611]

                (0,1) [0.5043] (1,1) [0]      (2,1) [0.6566]

                (0,2) [0.3553] (1,2) [0.6566] (2,2) [0]
            };
        \end{axis}
        \end{tikzpicture}
        \caption{\texttt{harvard500}}
    \end{subfigure}
    \begin{subfigure}{.24\textwidth}
        \centering
        \begin{tikzpicture}
        \begin{axis}[
            width=4.3cm,
            height=4.3cm,
            axis lines=box,
            ytick={0,1,2},
            yticklabels={,,},
            xtick={0,1,2},
            xticklabels={$\mathrm{SC}_{\text{\texttt{our}}}^{\vphantom{\text{\texttt{b}}}}$,$\mathrm{TC}^{\text{\texttt{b}}}_{\text{\texttt{our}}}$,$\mathrm{TC}^{\text{\texttt{r}}\vphantom{\text{\texttt{b}}}}_{\text{\texttt{our}}}$},
            tick label style={font=\scriptsize},
            colormap name=viridis,
            point meta min=0,
            point meta max=1]
        \addplot[heatcell]
            coordinates {
                (0,0) [0]      (1,0) [0.5902] (2,0) [0.5980]

                (0,1) [0.5902] (1,1) [0]      (2,1) [0.8749]

                (0,2) [0.5980] (1,2) [0.8749] (2,2) [0]
            };
        \end{axis}
        \end{tikzpicture}
        \caption{\texttt{roget}}
    \end{subfigure}
    \begin{subfigure}{.24\textwidth}
        \centering\rlap{%
        \begin{tikzpicture}
        \begin{axis}[
            width=4.3cm,
            height=4.3cm,
            axis lines=box,
            ytick={0,1,2},
            yticklabels={,,},
            xtick={0,1,2},
            xticklabels={$\mathrm{SC}_{\text{\texttt{our}}}^{\vphantom{\text{\texttt{b}}}}$,$\mathrm{TC}^{\text{\texttt{b}}}_{\text{\texttt{our}}}$,$\mathrm{TC}^{\text{\texttt{r}}\vphantom{\text{\texttt{b}}}}_{\text{\texttt{our}}}$},
            tick label style={font=\scriptsize},
            colorbar,
            colorbar style={
              ylabel={$\isim_k$},
              ylabel style={font=\scriptsize},
              yticklabel style={font=\scriptsize}
            },
            colormap name=viridis,
            point meta min=0,
            point meta max=1]
        \addplot[heatcell]
            coordinates {
                (0,0) [0.000007] (1,0) [0.8960] (2,0) [0.4348]

                (0,1) [0.8960]   (1,1) [0]      (2,1) [0.9433]

                (0,2) [0.4348]   (1,2) [0.9433] (2,2) [0]
            };
        \end{axis}
        \end{tikzpicture}}
        \caption{\texttt{p2p-Gnutella09}}
    \end{subfigure}

    \caption{Top $k$ intersection similarity ($\isim_k$) for directed graphs between the rankings induced by the vectors of $f$-subgraph centrality, $f$-broadcast, and $f$-receive centrality, with $f(x)=\exp(x)$ and $k=\lceil m/10 \rceil$, computed with the line graph approach ($\mathrm{SC}_{\text{\texttt{LG}}}$, $\mathrm{TC}^{\text{\texttt{b}}}_{\text{\texttt{LG}}}$, and $\mathrm{TC}^{\text{\texttt{r}}}_{\text{\texttt{LG}}}$) and Algorithms \ref{a:subgraph_directed} and \ref{a:tc_directed} ($\mathrm{SC}_{\text{\texttt{our}}}$, $\mathrm{TC}^{\text{\texttt{b}}}_{\text{\texttt{our}}}$, and $\mathrm{TC}^{\text{\texttt{r}}}_{\text{\texttt{our}}}$).} 
    \label{f:intersection_similarity_directed}
\end{figure}

The scores are summarised in six heatmaps in \cref{f:intersection_similarity_undirected}~and~\ref{f:intersection_similarity_directed}, where we report the value of $\isim_k$ between edge $f$-subgraph centrality and edge $f$-total communicability, with $f=\exp$ and $k=\lceil m/10 \rceil$, computed with both the line-graph-based approach and Algorithms~\ref{a:subgraph_undirected}--\ref{a:tc_directed}. From the results, we observe that the values of intersection similarity are close to (or exactly) zero in all the diagonals, which means that the rankings induced by the centrality vectors computed with our algorithms are almost (or exactly) the same as those obtained by using the line graph. This implies that our approach is able to reproduce the rankings of the baseline approach at a fraction of the computational cost. This observation is in line with the numerical errors measured in the previous experiment, which are close or sometimes below machine precision. Remarkably, the largest non-zero diagonal element is obtained in an example, \texttt{harvard500}, in which several edges have the same edge subgraph centrality, which means that the $\isim_k$ score could have been induced by a different ordering of the nodes (edges) in the line graph.

Regarding the off-diagonal entries of the matrices in \cref{f:intersection_similarity_undirected}, they show that, in the undirected case, the rankings induced by edge total communicability may align with those given by the (much more computationally intensive to compute) edge subgraph centrality. This observation does not translate to the directed case, where the relatively high values of $\isim_k$ in the off-diagonal entries imply that the rankings given by $f$-subgraph centrality differ substantially from those given by $f$-broadcast or $f$-receive centrality scores.

\section{Conclusions and future work}\label{s:conlcusions}


In this paper, we derived exact identities for computing matrix-function-based edge centralities using node-level matrices. From a computational perspective, this formulation reduces the time complexity of evaluating edge subgraph centrality from $\mathcal O(m^3)$ to $\mathcal O(n^3)$, while also decreasing the working memory required for computing edge total communicability. The proposed algorithms are built on a block-matrix technique to handle the necessary computation of the divided difference of $f$, relying only on a black-box routine for computing $f$ with matrix arguments.

Beyond algorithmic efficiency, these identities offer theoretical interpretations of such line-graph-based measures. We showed that edge total communicability reduces to combinations of node-level quantities, especially in the directed case, where broadcast and receive centralities coincide with the corresponding centralities of the target and source nodes, respectively. In the undirected case, the total communicability can still be decomposed into node-level quantities, while better reflecting the structural differences between edge-to-edge and node-to-node information flow. Similar equivalences can also be derived for edge eigenvector centrality. 
By contrast, edge subgraph centrality generally captures richer edge-level information; in the undirected case, its expression involves the signless Laplacian and the divided difference of $f$ at $-2$, while in both the directed and undirected cases, a communicability term accounts for interactions between the endpoints that cannot, in general, be recovered from a combination of node-level centrality scores.

Several directions for future research remain open. Extending the present identities to weighted graphs would require an appropriate generalisation of the line graph and its associated incidence matrices. More broadly, the identities developed in this paper may be useful in applications involving matrix functions of line-graph adjacency matrices, beyond the centrality measures considered here. Potential applications include the analysis of dynamical processes on line graphs and signal processing on the edge space. Investigating these problems and identifying the settings in which the proposed reformulations yield computational advantages are promising directions for future work.

\section*{Disclosure on AI use}
The technique used to prove \cref{p:Deltaz_exp/res_in_cP} was suggested by Gemini 4 Argon and improves an earlier version of the proof, which required the additional assumption $|z|<R_f$ and explicitly used the expressions of $b_h$ to derive the same result. 

\section*{Acknowledgements}

The authors would like to thank Professor Michele Benzi for the insightful discussions during the preparation of this manuscript.

\section*{\refname}
\printbibliography[heading=none]

@article{AlmHigh2011,
    author = {{A. H. Al-Mohy} and Higham, Nicholas J.}, %{{Al-Mohy, Awad H.} and Higham, Nicholas J.},
    title = {Computing the Action of the Matrix Exponential, with an Application to Exponential Integrators},
    journal = {SIAM Journal on Scientific Computing},
    volume = {33},
    number = {2},
    pages = {488-511},
    year = {2011},
    doi = {10.1137/100788860},
    URL = {https://doi.org/10.1137/100788860},
eprint = {https://doi.org/10.1137/100788860},
}

@article{networkx,
  author    = {Aric A. Hagberg and Daniel A. Schult and Pieter J. Swart},
  title     = {Exploring Network Structure, Dynamics, and Function using {NetworkX}},
  journal   = {Proceedings of the 7th Python in Science Conference (SciPy2008)},
  pages     = {11--15},
  year      = {2008},
  editor    = {Gaël Varoquaux and Travis Vaught and Jarrod Millman},
  address   = {Pasadena, CA, USA},
  url       = {https://networkx.org/},
}

@article{ABCMPkemeny2023,
author = {Altafini, Diego and Bini, Dario A. and Cutini, Valerio and Meini, Beatrice and Poloni, Federico},
title = {An Edge Centrality Measure Based on the Kemeny Constant},
journal = {SIAM Journal on Matrix Analysis and Applications},
volume = {44},
number = {2},
pages = {648-669},
year = {2023},
doi = {10.1137/22M1486728},
URL = {https://doi.org/10.1137/22M1486728},
eprint = {https://doi.org/10.1137/22M1486728},
}

@article{everett1999centrality,
  title={The centrality of groups and classes},
  author={Everett, Martin G and Borgatti, Stephen P},
  journal={The Journal of mathematical sociology},
  volume={23},
  number={3},
  pages={181--201},
  year={1999},
  publisher={Taylor \& Francis}
}

@article{giscard2018centrality,
  title={A centrality measure for cycles and subgraphs II},
  author={Giscard, Pierre-Louis and Wilson, Richard C},
  journal={Applied Network Science},
  volume={3},
  number={1},
  pages={9},
  year={2018},
  publisher={Springer}
}

@article{ArrBen2016,
author = {Arrigo, Francesca and Benzi, Michele},
title = {Edge Modification Criteria for Enhancing the Communicability of Digraphs},
journal = {SIAM Journal on Matrix Analysis and Applications},
volume = {37},
number = {1},
pages = {443-468},
year = {2016},
doi = {10.1137/15M1034131},
URL = {https://doi.org/10.1137/15M1034131},
eprint = {https://doi.org/10.1137/15M1034131},
}

@article{ArrBen2016UpDown,
author = {Arrigo, Francesca and Benzi, Michele},
title = {Updating and downdating techniques for optimizing network communicability},
journal = {SIAM Journal on Scientific Computing},
volume = {38},
number = {1},
pages = {B25-B49},
year = {2016},
doi = {10.1137/140991923},
URL = { 
        https://doi.org/10.1137/140991923
},
eprint = { 
        https://doi.org/10.1137/140991923
}
}

@article{ArrBerFil2025,
author = {Arrigo, Francesca and Bertaccini, Daniele and Filippo, Alessandro},
title = {Updating Katz Centrality by Counting Walks},
journal = {SIAM Journal on Matrix Analysis and Applications},
volume = {46},
number = {4},
pages = {2449-2474},
year = {2025},
doi = {10.1137/24M1713995},
URL = {https://doi.org/10.1137/24M1713995},
eprint = {https://doi.org/10.1137/24M1713995},
}

@article{ArrHigNof2020,
    author = {Arrigo, Francesca and Higham, Desmond J. and Noferini, Vanni},
    title = {Beyond non-backtracking: non-cycling network centrality measures},
    journal = {Proceedings of the Royal Society A: Mathematical, Physical and Engineering Sciences},
    volume = {476},
    number = {2235},
    pages = {20190653},
    year = {2020},
    month = {03},
    issn = {1364-5021},
    doi = {10.1098/rspa.2019.0653},
    url = {https://doi.org/10.1098/rspa.2019.0653},
    eprint = {https://royalsocietypublishing.org/rspa/article-pdf/doi/10.1098/rspa.2019.0653/359244/rspa.2019.0653.pdf},
}

@article{BagFenReiRod2014,
title = {Analysis of directed networks via partial singular value decomposition and Gauss quadrature},
author = {J. Baglama and C. Fenu and L. Reichel and G. Rodriguez},
journal = {Linear Algebra and its Applications},
volume = {456},
pages = {93-121},
year = {2014},
note = {Special Issue on Matrix Functions},
issn = {0024-3795},
doi = {https://doi.org/10.1016/j.laa.2014.05.018},
url = {https://www.sciencedirect.com/science/article/pii/S0024379514003097},
}

@article{BenBoi2020,
    author = {Benzi, Michele
          and Boito, Paola},
    title = {Matrix functions in network analysis},
    journal = {GAMM - Mitteilungen},
    volume = {43},
    number = {3},
%    pages = {},
    year = {2020},
    doi = {10.1002/gamm.202000012},
    URL = {https://doi.org/10.1002/gamm.202000012},
}

@article{BenEstKLy2013,
author = {Benzi, Michele 
    and Estrada, Ernesto 
    and Klymko, Christine},
title = {Ranking hubs and authorities using matrix functions},
year = {2013},
language = {English},
volume = {438},
pages = {2447--2474},
journal = {Linear Algebra and its Applications},
issn = {0024-3795},
publisher = {Elsevier Inc.},
url = {https://doi.org/10.1016/j.laa.2012.10.022},
doi = {10.1016/j.laa.2012.10.022},
}

@article{BenKly2013,
    author = {Benzi, Michele and Klymko, Christine},
    title = {Total communicability as a centrality measure},
    journal = {Journal of Complex Networks},
    volume = {1},
    number = {2},
    pages = {124-149},
    year = {2013},
    month = {05},
    issn = {2051-1310},
    doi = {10.1093/comnet/cnt007},
    url = {https://doi.org/10.1093/comnet/cnt007},
    eprint = {https://academic.oup.com/comnet/article-pdf/1/2/124/7093013/cnt007.pdf},
}

@article{BenKly2015,
    author = {Benzi, Michele
          and Klymko, Christine},
    title = {On the Limiting Behavior of Parameter-Dependent Network Centrality Measures},
    journal = {SIAM Journal on Matrix Analysis and Applications},
    volume = {36},
    number = {2},
    pages = {686-706},
    year = {2015},
    doi = {10.1137/130950550},
    URL = {https://doi.org/10.1137/130950550},
    eprint = {https://doi.org/10.1137/130950550},
}

@article{BerGraSimSto2026,
    author = {Bergermann, Kai
          and Gravili, Francesco
          and Simoncini, Valeria
          and Stoll, Martin},
    title = {Edge-based Katz centralities for spatio-temporal multiplex networks},
    year = {2026},
    eprint={2609.24638},
    archivePrefix={arXiv},
    primaryClass={math.NA},
    url={https://arxiv.org/abs/2609.24638}, 
    doi = {10.48550/arXiv.2609.24638},
}

@article{BinMeiPol2026,
    author = {Bini, Dario A and Meini, Beatrice and Poloni, Federico},
    title = {The derivative of Kemeny’s constant as a centrality measure in undirected graphs},
    journal = {IMA Journal of Numerical Analysis},
    pages = {drag050},
    year = {2026},
    month = {08},
    issn = {0272-4979},
    doi = {10.1093/imanum/drag050},
    url = {https://doi.org/10.1093/imanum/drag050},
    eprint = {https://academic.oup.com/imajna/advance-article-pdf/doi/10.1093/imanum/drag050/70672651/drag050.pdf},
}

@article{Bonacich1987,
  title={Power and centrality: A family of measures},
  author={Bonacich, Phillip},
  journal={American journal of sociology},
  volume={92},
  number={5},
  pages={1170--1182},
  year={1987},
  publisher={University of Chicago Press}
}

@article{BroLeh2019,
	author = {Br\"{o}hl, Timo and Lehnertz, Klaus},
	title = {Centrality-based identification of important edges in complex networks},
	journal = {Chaos: An Interdisciplinary Journal of Nonlinear Science},
	volume = {29},
	number = {3},
	pages = {033115},
	year = {2019},
	month = {03},
	issn = {1054-1500},
	doi = {10.1063/1.5081098},
	url = {https://doi.org/10.1063/1.5081098},
	eprint = {https://pubs.aip.org/aip/cha/article-pdf/doi/10.1063/1.5081098/14046404/033115_1_online.pdf},
}

@article{BroLeh2022,
	author = {Br\"{o}hl, Timo and Lehnertz, Klaus},
    title = {A straightforward edge centrality concept derived from generalizing degree and strength},
    journal = {Scientific Reports},
	volume = {12},
	number = {1},
	pages = {4407},
	year = {2022},
	month = {03},
	issn = {2045-2322},
	doi = {10.1038/s41598-022-08254-5},
	url = {https://doi.org/10.1038/s41598-022-08254-5},
}

@article{CipDurTud2021,
  title = {Nonlocal {P}agerank},
  author = {Cipolla, Stefano and Durastante, Fabio and Tudisco, Francesco},
  journal = {ESAIM: Mathematical Modelling and Numerical Analysis},
  volume = {55},
  number = {1},
  pages = {77--97},
  year = {2021},
  doi={10.1051/m2an/2020071}
}

@article{CMPR2018,
    author = {Criado, Regino 
    and Moral, Santiago 
    and Pérez, Ángel 
    and Romance, Miguel},
    title = {On the edges’ {P}age{R}ank and line graphs},
    journal = {Chaos: An Interdisciplinary Journal of Nonlinear Science},
    volume = {28},
    number = {7},
    pages = {075503},
    year = {2018},
    month = {07},
    issn = {1054-1500},
    doi = {10.1063/1.5020127},
    url = {https://doi.org/10.1063/1.5020127},
}

@article{CveRowSim2007,
    author = {Cvetković, Dragoš
            and Rowlinson, Peter
            and Simić, Slobodan K.},
    title = {Signless Laplacians of finite graphs},
    journal = {Linear Algebra and its Applications},
    volume = {423},
    number = {1},
    pages = {155-171},
    year = {2007},
    issn = {0024-3795},
    doi = {10.1016/j.laa.2007.01.009},
    url = {https://www.sciencedirect.com/science/article/pii/S0024379507000316},
}

@article{DCCMatRei2020,
    author = {De la Cruz Cabrera, Omar
          and Matar, Mona
          and Reichel, Lothar},
    title = {Edge importance in a network via line graphs and the matrix exponential},
    journal = {Numerical Algorithms},
    volume = {83},
    pages = {807-832},
    year = {2020},
    doi = {10.1007/s11075-019-00704-y},
    URL = {https://doi.org/10.1007/s11075-019-00704-y},
}

@article{DCCMatRei2021,
    author = {De la Cruz Cabrera, Omar
          and Matar, Mona
          and Reichel, Lothar},
    title = {Centrality measures for node-weighted networks via line graphs and the matrix exponential},
    journal = {Numerical Algorithms},
    volume = {88},
    %number = {2},
    pages = {1572-9265},
    year = {2021},
    doi = {10.1007/s11075-020-01050-0},
    URL = {https://doi.org/10.1007/s11075-020-01050-0},
}

@article{DeMeo2012,
title = {A novel measure of edge centrality in social networks},
author = {{De Meo}, Pasquale
        and Ferrara, Emilio
        and Fiumara, Giacomo
        and Ricciardello, Angela},
journal = {Knowledge-Based Systems},
volume = {30},
pages = {136-150},
year = {2012},
issn = {0950-7051},
doi = {https://doi.org/10.1016/j.knosys.2012.01.007},
url = {https://www.sciencedirect.com/science/article/pii/S0950705112000160},
}

@article{EstHigh2010,
author = {Estrada, Ernesto and Higham, Desmond J.},
title = {Network Properties Revealed through Matrix Functions},
journal = {SIAM Review},
volume = {52},
number = {4},
pages = {696-714},
year = {2010},
doi = {10.1137/090761070},
URL = {https://doi.org/10.1137/090761070},
}

@article{EstRod2005,
  title = {Subgraph centrality in complex networks},
  author = {Estrada, Ernesto and Rodr\'{\i}guez-Vel\'azquez, Juan A.},
  journal = {Phys. Rev. E},
  volume = {71},
  issue = {5},
  pages = {056103},
  numpages = {9},
  year = {2005},
  month = {5},
  publisher = {American Physical Society},
  doi = {10.1103/PhysRevE.71.056103},
  url = {https://link.aps.org/doi/10.1103/PhysRevE.71.056103}
}

@article{EvaLam2010,
    title = {Line graphs of weighted networks for overlapping communities},
    author = {Evans, Tim S. 
        and Lambiotte, Renaud},
    year = {2010},
    month = {9},
    journal = {The European Physical Journal B},
    volume = {77},
    number = {2},
    pages = {265--272},
    doi = {10.1140/epjb/e2010-00261-8},
    url = {https://doi.org/10.1140/epjb/e2010-00261-8},
}

@article{FasBetSpo2022,
    title = {Edges in brain networks: Contributions to models of structure and function},
    author = {Faskowitz, Joshua and Betzel, Richard F. and Sporns, Olaf},
    journal = {Network Neuroscience},
    volume = {6},
    number = {1},
    pages = {1-28},
    year = {2022},
    month = {02},
    issn = {2472-1751},
    doi = {10.1162/netn_a_00204},
    url = {https://doi.org/10.1162/netn_a_00204},
    eprint = {https://direct.mit.edu/netn/article-pdf/6/1/1/1984252/netn_a_00204.pdf},
}

@article{FenMarReiRod2013,
author = {Fenu, C. and Martin, D. and Reichel, L. and Rodriguez, G.},
title = {Network Analysis via Partial Spectral Factorization and Gauss Quadrature},
journal = {SIAM Journal on Scientific Computing},
volume = {35},
number = {4},
pages = {A2046-A2068},
year = {2013},
doi = {10.1137/130911123},
URL = {https://doi.org/10.1137/130911123},
}

@article{ForLatMar2004,
  title = {Method to find community structures based on information centrality},
  author = {Fortunato, Santo 
            and Latora, Vito 
            and Marchiori, Massimo},
  journal = {Phys. Rev. E},
  volume = {70},
  issue = {5},
  pages = {056104},
  numpages = {13},
  year = {2004},
  month = {11},
  publisher = {American Physical Society},
  doi = {10.1103/PhysRevE.70.056104},
  url = {https://link.aps.org/doi/10.1103/PhysRevE.70.056104}
}

@article{Ganesan2014,
  title = {Performance of sufficient conditions for distributed quality-of-service support in wireless networks},
  author = {Ganesan, Ashwin},
  year = {2004},
  month = {8},
  day = {1},
  journal = {Wireless Networks},
  volume = {20},
  issue = {6},
  pages = {1321--1334},
  issn = {1572-8196},
  doi = {10.1007/s11276-013-0680-z},
  url = {https://doi.org/10.1007/s11276-013-0680-z}
}

@article{GirNew2002,
    author = {Girvan, Michelle
    and Newman, Mark E. J. },
    title = {Community structure in social and biological networks},
    journal = {Proceedings of the National Academy of Sciences},
    volume = {99},
    number = {12},
    pages = {7821-7826},
    year = {2002},
    doi = {10.1073/pnas.122653799},
    URL = {https://www.pnas.org/doi/abs/10.1073/pnas.122653799},
    eprint = {https://www.pnas.org/doi/pdf/10.1073/pnas.122653799},
}

@book{newman2018networks,
  title={Networks},
  author={Newman, Mark},
  year={2018},
  publisher={Oxford university press}
}

@article{mathad2025closeness,
  title={Closeness Centrality Weight and Edge Closeness Centrality Weight of Graphs},
  author={Mathad, Veena and Pavithra, M},
  journal={Dynamics of Continuous, Discrete and Impulsive Systems-Series B: Applications and Algorithms},
  volume={32},
  pages={109--124},
  year={2025}
}

@incollection{whitney1992congruent,
  title={Congruent graphs and the connectivity of graphs},
  author={Whitney, Hassler},
  booktitle={Hassler Whitney Collected Papers},
  pages={61--79},
  year={1992},
  publisher={Springer}
}

@article{Huang2x2019,
author = {Huang,Xiaodi and Huang, Weidong},
title = {Eigenedge: A measure of edge centrality for big graph exploration},
journal = {Journal of Computer Languages},
volume = {55},
pages = {100925},
year = {2019},
issn = {2590-1184},
doi = {https://doi.org/10.1016/j.cola.2019.100925},
url = {https://www.sciencedirect.com/science/article/pii/S2590118419300486}}

@article{Katz1953, 
    author={Katz, Leo},
    title={A New Status Index Derived from Sociometric Analysis},
    journal={Psychometrika},
    volume={18},
    number={1},
    year={1953},
    pages={39–43},
    doi={10.1007/BF02289026}, 
    url={https://doi.org/10.1007/BF02289026}, 
}

@article{KimSonJeo2010,
  title = {Finding communities in directed networks},
  author = {Kim, Youngdo 
  and Son, Seung-Woo 
  and Jeong, Hawoong},
  journal = {Phys. Rev. E},
  volume = {81},
  issue = {1},
  pages = {016103},
  numpages = {9},
  year = {2010},
  month = {1},
  publisher = {American Physical Society},
  doi = {10.1103/PhysRevE.81.016103},
  url = {https://link.aps.org/doi/10.1103/PhysRevE.81.016103}
}

@article{Krawczyk2011,
    title = {Line graphs as social networks},
    author = {Krawczyk, M.J. 
        and Muchnik, L.  
        and Mańka-Krasoń, A. 
        and Kułakowski, K.},
    journal = {Physica A: Statistical Mechanics and its Applications},
    volume = {390},
    number = {13},
    pages = {2611-2618},
    year = {2011},
    issn = {0378-4371},
    doi = {https://doi.org/10.1016/j.physa.2011.03.009},
    url = {https://www.sciencedirect.com/science/article/pii/S0378437111001993},
}

@article{KucWasSki2022,
    author={Kucharczuk, Natalia and Wąs, Tomasz and Skibski, Oskar},
    title={{P}age{R}ank for Edges: Axiomatic Characterization},
    volume={36},
    url={https://ojs.aaai.org/index.php/AAAI/article/view/20444},
    DOI={10.1609/aaai.v36i5.20444},
    number={5},
    journal={Proceedings of the AAAI Conference on Artificial Intelligence}, 
    year={2022},
    month={6},
    pages={5108-5115}
}

@article{MorKre1997,
    title={Concurrent partnerships and the spread of HIV},
    author={Morris, Martina
        and Kretzschmar, Mirjam},
    year={1997},
    journal={AIDS}, 
    volume={11},
    number={5},
    url={https://doi.org/10.1097/00002030-199705000-00012},
    doi={10.1097/00002030-199705000-00012},
    month={6},
    pages={641--648},
}

@article{Nacher2004,
    title = {Clustering under the line graph transformation: application to reaction network},
    author = {Nacher, Jose C.
        and Ueda, Nobuhisa
        and Yamada, Takuji
        and Kanehisa, Minoru
        and Akutsu, Tatsuya},
  year = {2004},
  month = {12},
  day = {1},
  journal = {BMC Bioinformatics},
  volume = {5},
  issue = {1},
  pages = {207},
  issn = {1471-2105},
  doi = {10.1186/1471-2105-5-207},
  url = {https://doi.org/10.1186/1471-2105-5-207}
}

@article{NosRei2025sensitivity,
author = {Noschese, Silvia and Reichel, Lothar},
title = {Sensitivity of Perron and Fiedler Eigenpairs to Structural Perturbations of a Network},
journal = {Numerical Linear Algebra with Applications},
volume = {32},
number = {5},
pages = {e70041},
doi = {10.1002/nla.70041},
url = {https://onlinelibrary.wiley.com/doi/abs/10.1002/nla.70041},
eprint = {https://onlinelibrary.wiley.com/doi/pdf/10.1002/nla.70041},
year = {2025},
}

@inproceedings{Pung2022,
	title = {A road network simplification algorithm that preserves topological properties},
    author = {Pung, Jinyoung
        and D'Souza, Raissa M.
        and Ghosal, Dipak
        and Zhang, Michael},
    journal = {Applied Network Science},
    year = {2022},
    month = {12},
    day = {1},
    volume = {7},
    number = {1},
    pages = {79},
    url = {https://doi.org/10.1007/s41109-022-00521-8},
    doi = {10.1007/s41109-022-00521-8},
}

@inproceedings{Ramadan2020,
  author={Ramadan, Abdelrahman 
        and Elbery, Ahmed 
        and Zorba, Nizar 
        and Hassanein, Hossam S.},
  booktitle={ICC 2020 - 2020 IEEE International Conference on Communications (ICC)}, 
  title={Traffic Forecasting using Temporal Line Graph Convolutional Network: Case Study}, 
  year={2020},
  volume={},
  number={},
  pages={1-6},
  doi={10.1109/ICC40277.2020.9149233},
}

@article{Schweitzer2023,
    author = {Schweitzer, Marcel},
    title = {Sensitivity of Matrix Function Based Network Communicability Measures: Computational Methods and A Priori Bounds},
    journal = {SIAM Journal on Matrix Analysis and Applications},
    volume = {44},
    number = {3},
    pages = {1321-1348},
    year = {2023},
    doi = {10.1137/23M1556708},
    URL = {https://doi.org/10.1137/23M1556708},
    eprint = {https://doi.org/10.1137/23M1556708},
}

@inproceedings{SchSeg2018,
  author={Schaub, Michael T. and Segarra, Santiago},
  booktitle={2018 IEEE Global Conference on Signal and Information Processing (GlobalSIP)}, 
  title={Flow Smoothing and Denoising: Graph Signal Processing in the Edge-Space}, 
  year={2018},
  volume={},
  number={},
  pages={735-739},
  doi={10.1109/GlobalSIP.2018.8646701},
}

@article{SZSRS2021,
    author = {Schaub, Michael T. 
            and Zhu, Yu 
            and Seby, Jean-Baptiste 
            and Roddenberry, T. Mitchell 
            and Segarra, Santiago},
    title = {Signal processing on higher-order networks: Livin’ on the edge... and beyond},
    journal = {Signal Processing},
    volume = {187},
    pages = {108149},
    year = {2021},
    issn = {0165-1684},
    doi = {10.1016/j.sigpro.2021.108149},
    url = {https://www.sciencedirect.com/science/article/pii/S0165168421001870},
}

@article{Sun2024,
    author = {Sun, Huili 
            and Rosenblatt, Matthew 
            and Dadashkarimi, Javid 
            and Rodriguez, Raimundo 
            and Tejavibulya, Link 
            and Scheinost, Dustin},
    title = {Edge-centric network control on the human brain structural
     network},
    journal = {Imaging Neuroscience},
    volume = {2},
    pages = {imag-2-00191},
    year = {2024},
    month = {06},
    issn = {2837-6056},
    doi = {10.1162/imag_a_00191},
    url = {https://doi.org/10.1162/imag_a_00191},
    eprint = {https://direct.mit.edu/imag/article-pdf/doi/10.1162/imag_a_00191/2380221/imag_a_00191.pdf},
}

@inproceedings{TMCRF2013,
    author = {Teixeria, Andreia Sofia
        and Monteiro, Pedro T
        and Carri\c{c}o, João A
        and Ramirez, Mário
        and Francisco, Alexandre P},
    title = {Spanning edge betweenness},
    booktitle = {Workshop on mining and learning with graphs},
    year = {2013},
    volume = {24},
    pages = {27--31},
}

@article{TudHig2021,
  author  = {Tudisco, Francesco and Higham, Desmond J.},
  title   = {Node and edge nonlinear eigenvector centrality for hypergraphs},
  journal = {Communications Physics},
  year    = {2021},
  volume  = {4},
  pages   = {201},
  doi     = {10.1038/s42005-021-00704-2}
}

@article{Yang2024,
      title={Effective Edge Centrality via Neighborhood-based Optimization}, 
      author={Renchi Yang},
      year={2024},
      eprint={2402.12623},
      archivePrefix={arXiv},
      primaryClass={cs.SI},
      url={https://arxiv.org/abs/2402.12623}, 
}

@article{Zager2008,
  title={Graph similarity scoring and matching},
  author={Zager, Laura A and Verghese, George C},
  journal={Applied mathematics letters},
  volume={21},
  number={1},
  pages={86--94},
  year={2008},
  publisher={Elsevier}
}

@article{SuiteSparse,
author = {Davis, Timothy A. and Hu, Yifan},
title = {The university of {F}lorida sparse matrix collection},
year = {2011},
issue_date = {November 2011},
publisher = {Association for Computing Machinery},
address = {New York, NY, USA},
volume = {38},
number = {1},
issn = {0098-3500},
url = {https://doi.org/10.1145/2049662.2049663},
doi = {10.1145/2049662.2049663},
journal = {ACM Trans. Math. Softw.},
month = {12},
articleno = {1},
numpages = {25},
note = {https://sparse.tamu.edu/}
}

@article{isim_article,
  title={Comparing top k lists},
  author={Fagin, R. and Kumar, R. and Sivakumar, D.},
  journal={SIAM J. Discret. Math.},
  year={2003},
  volume={17},
  pages={134-160},
  doi = {10.1137/S0895480102412856},
}

@InProceedings{LineGraph2Road,
    author={Wei, Zhengyang
    and Jing, Renzhi
    and He, Yiyi
    and Suckale, Jenny},
    editor={Favaro, Paolo
    and Kukelova, Zuzana
    and Maki, Atsuto
    and Rohrbach, Anna
    and Schindler, Konrad
    and Tombari, Federico},
    title={LineGraph2Road: Structural Graph Reasoning on Line Graphs for Road Network Extraction},
    booktitle={Computer Vision -- ECCV 2026},
    year={2026},
publisher={Springer Nature Switzerland},
    address={Cham},
pages={664--681},
isbn={978-3-032-36839-3},
doi = {10.1007/978-3-032-36839-3_36},
url = {https://doi.org/10.1007/978-3-032-36839-3_36},
}

@book{Bapat2010,
  title={Graphs and Matrices},
  author={Bapat, R.B.},
  isbn={9781848829817},
  lccn={2010927407},
  series={Universitext},
  year={2010},
  publisher={Springer London}
}

@book{BeiBag2021,
  title={Line Graphs and Line Digraphs},
  author={Beineke, Lowell W. 
  and Bagga, Jay S.},
  year={2021},
  publisher={Springer},
  series={Developments in Mathematics},
  volume={68},
  isbn={978-3-030-81384-0},
  doi={10.1007/978-3-030-81386-4}
}

@book{CCMR2015,
    title={Intentional Risk Management through Complex Networks Analysis},
    author = {Chapela, Victor 
    and Criado, Regino
    and Moral, Santiago
    and Romance, Miguel},
    year = {2015},
    publisher = {Springer},
    doi={10.1007/978-3-319-26423-3},
    url={https://link.springer.com/book/10.1007/978-3-319-26423-3},
}

@book{Estrada2011,
    author = {Estrada, Ernesto},
    title = {The Structure of Complex Networks: Theory and Applications},
    publisher = {Oxford University Press},
    year = {2011},
    month = {10},
    isbn = {9780199591756},
    doi = {10.1093/acprof:oso/9780199591756.001.0001},
    url = {https://doi.org/10.1093/acprof:oso/9780199591756.001.0001},
}

@book{Higham2008,
  title = {Functions of Matrices: Theory and Computation},
  shorttitle = {Functions of Matrices},
  author = {Higham, Nicholas J.},
  year = {2008},
  publisher = {{Society for Industrial and Applied Mathematics}},
  address = {Philadelphia},
  isbn = {978-0-89871-646-7},
}

@book{HorJon2012,
  title={Matrix {A}nalysis},
  author={Horn, Roger A and Johnson, Charles R},
  year={2012},
  edition ={2nd},
  publisher={Cambridge university press}
}

@Inbook{FroSim2008,
author="Frommer, Andreas
and Simoncini, Valeria",
editor="Schilders, Wilhelmus H. A.
and van der Vorst, Henk A.
and Rommes, Joost",
title="Matrix Functions",
bookTitle="Model Order Reduction: Theory, Research Aspects and Applications",
year="2008",
publisher="Springer Berlin Heidelberg",
address="Berlin, Heidelberg",
pages="275--303",
isbn="978-3-540-78841-6",
doi="10.1007/978-3-540-78841-6_13",
url="https://doi.org/10.1007/978-3-540-78841-6_13"
}

@book{saad2003,
  title={Iterative Methods for Sparse Linear Systems: Second Edition},
  author={Saad, Y.},
  isbn={9780898718003},
  series={Other Titles in Applied Mathematics},
  year={2003},
  publisher={Society for Industrial and Applied Mathematics (SIAM, 3600 Market Street, Floor 6, Philadelphia, PA 19104)}
}

\section*{Appendix}

\subsection{Other line graphs of digraphs}\label{app_ss:other_line_graphs}
While the line graph $\Gdir$ and its adjacency matrix $\Wdir$ are the most widely known (and used) edge-centric representations of digraphs, \cite{DCCMatRei2020} explored other definitions, which we briefly summarise below. 
Recall that the adjacency matrix $\Wdir=T^\top S$ of a directed line graph is entrywise defined as
\[ \bigl[\Wdir\bigr]_{u\to v,w\to y} = \delta_{vw},\]
where $\delta_{vw}$ is the Kronecker delta, and thus it encodes in its entries whether two edges in the graph $\vec G$ can be concatenated to form a walk of length two. 
In~\cite{DCCMatRei2020} the authors introduced three other line graphs, entrywise defined as follows:
\[
[\Wdir^\wedge]_{u\to v,w\to y} =\delta_{uw}, \qquad [\Wdir^{\vee}]_{u\to v,w\to y} = \delta_{vy}, \qquad [\Wdir^\leftarrow]_{u\to v,w\to y} = \delta_{uy}. 
\]
In our notation, it can be shown \cite[Proposition 2.5]{DCCMatRei2020} that
\[
\Wdir^\wedge = S^\top S, \qquad \Wdir^\vee = T^\top T, \qquad \Wdir^\leftarrow = S^\top T.
\]

In \cite{DCCMatRei2020} the authors also introduce the \textit{extended line graph adjacency matrix} as the symmetric matrix
\[
W^+ = 
\begin{bmatrix}
    \Wdir^\wedge & \Wdir^\leftarrow \\
    \Wdir & \Wdir^\vee
\end{bmatrix} =\begin{bmatrix}
    S^\top \\ T^\top 
\end{bmatrix}\begin{bmatrix}
    S &  T
\end{bmatrix}\in\mathbb{R}^{2m\times 2m},
\]
where $m=|\vec E|$ is the number of directed edges in the graph. 
Within this construction, each edge in $L(\vec G)$ appears twice; in the first $m$ rows, the focus for each edge is on how its source node interacts with the edge corresponding to each column. In the last $m$ rows, the focus shifts to the target nodes instead. 
In~\cite{DCCMatRei2020} the authors show that the exponential of $W^+$ can be computed as
\begin{equation}
\label{eq:expW+}
\operatorname{exp}({W^+}) = I + \begin{bmatrix}
    S^\top \\ T^\top 
\end{bmatrix}\operatorname{diag}\left(
\frac{\operatorname{exp}(d_1)-1}{d_1},\ldots,\frac{\operatorname{exp}(d_n)-1}{d_n} 
\right)\begin{bmatrix}
    S &  T
\end{bmatrix},
\end{equation}
where $d_u$ is the total degree, and present a small example to investigate the usefulness of $W^+$ in defining exponential-based edge centrality measures; see \cite[Section 6.1]{DCCMatRei2020}. They  concluded  ``\textit{that a matrix other than $W^+$ is needed to make the
exponential function meaningful for edges}''. Below we formalise this intuition, demonstrating that employing this matrix to define  any walk-based centrality measure cannot provide useful insights, regardless of the choice of $f\in\cP$.

The expression in~\eqref{eq:expW+} can be extended to a general function $f\in\cP$, provided that $\rho(W^+)<R_f$. Indeed, \cref{t:main} gives
\begin{equation}\label{eq:fW+}
f(W^+) = f(0) I + \begin{bmatrix}
    S^\top \\ T^\top 
\end{bmatrix} \Delta_0 f(\tilde D) \begin{bmatrix}
    S &  T
\end{bmatrix},
\end{equation}

where $\tilde D =SS^\top+TT^\top= \operatorname{diag}(d_1,\ldots,d_n)$ is the diagonal matrix containing the total degrees of the nodes. Note that, since $\Delta_0e^x = \varphi_1(x)=(\exp(x)-1)/x$, \eqref{eq:fW+} reduces to~\eqref{eq:expW+} when $f=\exp$.

Since $\begin{bmatrix}
    S & T
\end{bmatrix}\1 = \tilde D \1$ and $\begin{bmatrix}
    S & T
\end{bmatrix}^\top\1 = \1$,  we can compute the corresponding total communicability scores as follows: 
\[
f(W^+)\1
= f(0)\1 + \begin{bmatrix}
    S^\top \\ T^\top 
\end{bmatrix} \underbrace{\Delta_0 f(\tilde D) \tilde D}_{=f(\tilde D)-f(0)I} \1= \begin{bmatrix}
    S^\top \\ T^\top 
\end{bmatrix} f(\tilde D)\1
\]
Looking at the induced centralities of edges, $(u, v)$ will be assigned a score of~$f(d_u)$ when considered with a focus on its source node, and a score of~$f(d_v)$ when considered with a focus on its target node. Hence, for monotonic $f$, both the centrality score and the corresponding ranking offer no insight beyond what could be observed by simply looking at the total degree scores, which can be computed at a cost of~$\mathcal O(n)$. Similar reasoning applies to the case of subgraph-like centrality measures.

\end{document}